\documentclass[longauth]{aa}

\usepackage{graphicx}
\usepackage{subfigure}
\usepackage{float}
\usepackage{lipsum}
\usepackage{natbib}
\usepackage{comment}
\usepackage{ltablex}
\usepackage{array}
\usepackage{longtable}
\usepackage{tabularx}
\usepackage{xcolor}
\usepackage{xspace}
\usepackage[utf8]{inputenc}

\newcommand{\citeay}[1]{\citeauthor{#1} \citeyear{#1}}
\newcolumntype{L}[1]{>{\raggedright\arraybackslash}p{#1}}
\newcolumntype{C}[1]{>{\centering\arraybackslash}p{#1}}
\newcolumntype{R}[1]{>{\raggedleft\arraybackslash}p{#1}}

\usepackage{txfonts}
\usepackage[colorlinks=true, allcolors=blue,bookmarks=false]{hyperref}
\bibpunct{(}{)}{;}{a}{}{,}
\makeatletter
\renewcommand*\aa@pageof{, page \thepage{} of \pageref*{LastPage}}
\makeatother

\newcommand{\thethree}{{\sc The300}\xspace}

\newcommand{\planck}{\textit{Planck}\xspace}
\newcommand{\XMM}{\textit{XMM-Newton}\xspace}

\begin{document} 

\title{CHEX-MATE: Characterisation of galaxy clusters dynamical state with Zernike Polynomials on X-ray images}

\author{A. Ferragamo
          \inst{1,2}
          \and
           M. De Petris
           \inst{2,3}
           \and
          I. Bartalucci \inst{4,5}
          \and
          R. Wicker \inst{2}
          \and
          A. Benincasa \inst{2}
          \and          
          A. Bonafede \inst{6,7}
          \and
          H. Bourdin \inst{4,8}
          \and
          V. Capalbo \inst{2,24,25}
          \and
          F. De Luca \inst{4,8}
          \and
          S. Dupourqué \inst{16}
          \and 
          D. Eckert \inst{28}
          \and
          S. Ettori \inst{9,10}
          \and
          M. Gaspari \inst{11}
          \and
          F. Gastaldello \inst{5}
          \and
          R. Gavazzi \inst{26,27}
          \and
          S. Ghizzardi \inst{5}
          \and
          M. Gitti \inst{6,7}
          \and
          S. T. Kay \inst{12}
          \and
          L. Lovisari \inst{5,13}
          \and
          P. Mazzotta \inst{4,8}
          \and
          B. J. Maughan \inst{14}
          \and
          F. Oppizzi \inst{15}
          \and
          E. Pappalardo \inst {2}
          \and
          E. Pointecouteau \inst{16}
          \and
          G. W. Pratt \inst{17}
          \and
          E. Rasia \inst{18,19,20}
          \and
          M. Rossetti \inst{5}
          \and
          J. Sayers \inst{21}
          \and
          M. Sereno \inst{9,10}
          \and
          G. Yepes \inst {22,23}
          }

   \institute{
Dipartimento di Fisica “Ettore Pancini”, Università degli studi di Napoli “Federico II”, Via Cintia 21, I-80126 Napoli, Italy
\and
Dipartimento di Fisica, Sapienza Università di Roma, Piazzale Aldo Moro 5, I-00185 Roma, Italy\\
              \email{ferragamoantonio@gmail.com}
\and
INAF-Osservatorio Astronomico di Roma, Via Frascati 33, I-00078 Monteporzio Catone, Italy
\and
Dipartimento di Fisica, Università degli studi di Roma Tor Vergata, Via della Ricerca Scientifica 1, I-00133 Roma, Italy
\and
INAF/IASF-Milano, Via A. Corti 12, 20133 Milano, Italy
\and 
Dipartimento di Fisica e Astronomia (DIFA), Alma Mater Studiorum - Università di Bologna, via Gobetti 93/2, 40129 Bologna, Italy
\and
Istituto Nazionale di Astrofisica – Istituto di Radioastronomia (IRA), via Gobetti 101, 40129 Bologna, Italy
\and
INFN, Sezione di Roma ‘Tor Vergata’, Via della Ricerca Scientifica, 1, 00133, Roma, Italy
\and
INAF - Osservatorio di Astrofisica e Scienza dello Spazio di Bologna, via Piero Gobetti 93/3, I-40129 Bologna, Italy \label{inaf-oas}
\and
INFN, Sezione di Bologna, viale Berti Pichat 6/2, I-40127 Bologna, Italy \label{infn-bo}
\and
Department of Physics, Informatics and Mathematics, University of Modena and Reggio Emilia, 41125 Modena, Italy
\and
Jodrell Bank Centre for Astrophysics, Department of Physics and Astronomy, The University of Manchester, Manchester M13 9PL, UK
\and
Center for Astrophysics $|$ Harvard $\&$ Smithsonian, 60 Garden Street, Cambridge, MA 02138, USA
\and
HH Wills Physics Laboratory, University of Bristol, Bristol, UK
\and
INFN-Sezione di Genova, Via Dodecaneso 33, 16146, Genova, Italy
\and
IRAP, CNRS, Universit\'e de Toulouse, CNES, Toulouse, France
\and
Universit\'e Paris-Saclay, Universit\'e Paris Cit\'e, CEA, CNRS, AIM, 91191 Gif-sur-Yvette, France
\and
INAF -- Osservatorio Astronomico di Trieste, via Tiepolo 11, I-34131, Trieste, Italy
\and
IFPU, Institute for Fundamental Physics of the Universe, Via Beirut 2, 34014 Trieste, Italy
\and
Department of Physics; University of Michigan, Ann Arbor, MI 48109, USA
\and
California Institute of Technology, Pasadena, CA 91125, USA
\and
Departamento de F\'isica Te\'orica, Facultad de Ciencias, Universidad Aut\'onoma de Madrid, Modulo 8, E-28049 Madrid, Spain
\and
Centro de Investigaci\'on Avanzada en F\'isica Fundamental (CIAFF), Facultad de Ciencias, Universidad Aut\'onoma de Madrid, E-28049, Madrid, Spain
\and
D-Tails s.r.l., Via Agrigento 4/B, 00161 Rome, Italy
\and
Center for Life Nano- \& Neuro-Science, Istituto Italiano di Tecnologia, Viale Regina Elena 291, 00161 Rome, Italy
\and
Laboratoire d’Astrophysique de Marseille, CNRS, Aix-Marseille Universit\'e, CNES, Marseille, France
\and 
Institut d’Astrophysique de Paris, UMR 7095, CNRS, and Sorbonne Universit\'e, 98 bis boulevard Arago, 75014 Paris, France
\and
Department of Astronomy, University of Geneva, Ch. d’Ecogia 16, CH-1290 Versoix, Switzerland
}
\date{Accepted 20 December 2026}

  \abstract
{Galaxy clusters evolve from nodes in the cosmic web, changing their dynamical state over time. Reliable constraints on cosmological parameters require an accurate characterization of their dynamical state.}
{A continuous characterization of the dynamical state of galaxy clusters quantifies departures from the idealized picture of spherical, virialized halos. Among the various approaches to infer the dynamical state from image morphology at different wavelengths, we extend the application of Zernike Polynomials (ZPs), previously introduced for thermal Sunyaev-Zeldovich (tSZ) images, to X-ray observations. The method is adapted and calibrated to characterize the dynamical state of the CHEX-MATE sample, 118 galaxy clusters observed with \textit{XMM-Newton}.}
{We first assess the ability of ZPs to model the relevant morphological features of mock \XMM\ observations of clusters of the \textsc{The Three Hundred} simulation. A morphological indicator, $\mathcal{C}$, is then calibrated against the relaxation parameter, a three-dimensional measure of the cluster dynamical state. The correlation is optimized by selecting the order of the ZPs and the power applied to each coefficient in the definition of the $\mathcal{C}$ parameter. Foreground point-source contamination is included in the final indicator recipe.}
{Applying the proposed method to the CHEX-MATE sample yields a new dynamical characterization that correlates at  $87\%$ with the previous classification based on classical X-ray morphological indicators. We do not find evidence for a dependence of the cluster dynamical state on either redshift or mass. We also compare our results with the relaxation parameter inferred from Planck tSZ maps for the 21 clusters common to both samples, finding a correlation of about $50\%$. Although outliers are present, they can be mainly attributed to the different sensitivity of X-ray and tSZ observations to the morphological features of the intracluster gas.}
{The proposed approach provides an independent, continuous characterization of the CHEX-MATE dynamical state, complementing existing multi-wavelength and multi-tracer analyses.}
 

   \titlerunning{CHEX-MATE: characterisation of galaxy clusters dynamical state with ZPs on X-ray images}
   \maketitle

\section{Introduction}
Clusters of galaxies grow from dark matter (DM) halos where baryons, present in different phases, infall generating virialized objects that may approach an equilibrium state \citep{Voit:2005, Allen:2011, Borgani:2011}. These systems often exhibit a wide range of dynamical states because, besides gravitational processes such as mergers and accretion, non-gravitational mechanisms, including active galactic nuclei (AGN) feedback and turbulence, can significantly perturb the intra-cluster medium (ICM) \citep[e.g.,][]{Gaspari:2020}.
    
Departures from equilibrium, spherical symmetry, or smooth thermodynamic structure can bias the reconstruction of ICM density, temperature, and pressure profiles when these information are not properly accounted for in the modelling. Such effects can also propagate to cluster mass estimates, a key property for cosmological analyses \citep[see e.g.][]{Allen:2011, Planck:2020, Bocquet:2024, Ghirardini:2024}.

While weak-lensing observations provide robust measurements primarily sensitive to the total matter distribution, complementary constraints can be obtained from the baryonic component, which accounts for about $15\%$ of the total cluster mass and is mostly hosted by the hot ICM, with a smaller fraction in galaxies. These tracers can be used to infer the total mass of galaxy clusters, typically under simplifying assumptions such as hydrostatic equilibrium, a regular gas distribution, and self-similar scaling relations between observables and mass \citep{Kaiser:1986,Voit:2005}. Dynamical disturbances, including mergers and the presence of substructures, can violate these assumptions and introduce systematic biases \citep{Nagai:2007, Rasia:2012, Biffi:2016, Henson:2017, Pearce:2020, Gianfagna:2021}, commonly referred to as hydrostatic mass bias in the case of X-ray and SZ-based mass estimates \citep[for a review on this topic, see][]{Pratt:2019}. For this reason, an accurate characterization of the dynamical state is necessary.

Observations at X-ray and millimetre wavelengths, tracing the thermal bremsstrahlung emission \citep{Sarazin:1986} and the thermal Sunyaev–Zeldovich (tSZ) effect \citep{SZ:1972}, respectively, provide complementary information on the distribution of the hot ICM within clusters. Starting from early approaches based on visual classification of X-ray images \citep{Jones:1992}, the study of ICM morphology has progressively moved towards quantitative proxies. Several indicators have been applied to X-ray maps to identify morphological features associated with the degree of cluster relaxation, including measures of asymmetries, substructures, concentration, centroid shifts, and multipole moments of the surface-brightness distribution \citep[see e.g.][]{Buote:1995, Poole:2006, Santos:2008, Cassano:2010, Lovisari:2017, Ge:2018, Yuan:2020}. Other methods combine information from optical and ICM tracers, for instance by measuring offsets between the brightest cluster galaxy (BCG), the X-ray centroid or peak, and the tSZ signal \citep[see e.g.][]{Rossetti:2016, Lopes:2018, Zenteno:2020}. More recently, alternative metrics have also been proposed based on the power spectra of matter and gas distributions and on their cross-correlation \citep{Cerini:2023}.

In parallel, the dynamical state of galaxy clusters and its connection with cluster observables have also been investigated using hydrodynamical simulations. These simulations provide direct access to the three-dimensional distribution of DM and baryons, as well as to the evolutionary history of each system \citep[e.g.][]{Rasia:2013, Cui:2017, Cialone:2018, DeLuca:2021}. These studies have shown that the definition of the dynamical state is not unique and a binary classification in relaxed and disturbed systems depends to the chosen indicators \citep{Pinkney:1996, Bohringer:2010, Haggar:2024}.

A novel approach to quantifying the dynamical state of galaxy clusters was introduced in \citet{Capalbo:2021}. In this method, Zernike Polynomials (ZPs) are used to model mock images of tSZ signal realized for synthetic clusters extracted from {\sc the three hundred} project\footnote{\url{https://www.nottingham.ac.uk/astronomy/The300/index.php}} \citep[hereafter \thethree;][]{Cui:2018}, and an indicator of the dynamical state is derived from the resulting ZP decomposition. 
The ZP-based method was subsequently applied to real tSZ observations, first to nearby galaxy clusters observed by the \planck satellite \citep{Capalbo:2025} and, more recently, to the NIKA2 Large Program SZ sample \citep{Pappalardo:2025}, which was observed at higher angular resolution with the NIKA2 camera \citep[$\sim 12\arcsec$ and $\sim 18\arcsec$ at 260 GHz and 150 GHz, respectively; see][]{Adam:2018, Perotto:2020}.

In this work, we continue this series of investigation by studying the morphology of \XMM images with ZPs-based indicators for 116 clusters of the Cluster HEritage project\footnote{\url{http://xmm-heritage.oas.inaf.it/}} with \XMM{} -- Mass Assembly and Thermodynamics at the Endpoint of structure formation \citep[CHEX-MATE;][]{CHEXMATE:2021}. In particular, we compare the results of the ZPs approach with other common morphological indicators presented in \citet{Campitiello:2022} and with simulations from \thethree project.

The paper is structured as follows. Section~\ref{sec:Dataset} describes the observed CHEX-MATE sample and the mock catalogue. Section~\ref{sec:DSI} introduces the criteria used to define the dynamical state of simulated clusters, whereas the morphological analysis based on ZPs and the calibration of the ZPs-based indicators using simulations is described in Section~\ref{sec:ZP}. The results obtained for the observed sample are presented in Section~\ref{sec:Results}. Finally, we summarise and discuss our findings in Section~\ref{sec:Conclu}.

\section{Dataset}\label{sec:Dataset}
\subsection{CHEX-MATE sample}\label{sec:CHEX}

The observed CHEX-MATE\footnote{\url{http://xmm-heritage.oas.inaf.it/}} project aims to study the ultimate products of cosmic structure growth in both time and mass. The sample is a minimally biased selection of 118 galaxy clusters with high signal-to-noise ($S/N > 6.5$) from the \planck PSZ2 catalogue \citep{Planck:2016} followed up with an homogeneous X-ray coverage performed with the \XMM telescope using the European Photon Imaging Camera \citep[EPIC, see][]{Turner:2001, Struder:2001}. The sample span the mass\footnote{$M_{500}$ is the mass confined inside a sphere, with radius $R_{500}$, where the density is 500 times $\rho_{crit}(z)$, the Universe critical density at cluster redshift $z$.} range $M_{500} = [2-15]\times 10^{14} M_{\odot}$ and redshift range $z = [0.05-0.6]$ divided into two subsamples. Tier-1 collects nearby clusters ($z<0.2$) with masses up to $9\times 10^{14} M_{\odot}$, while Tier-2 gathers the most massive clusters with $M_{500}$ > 7.25$\times 10^{14} M_{\odot}$ and extends up to $z\sim0.6$. For this work, we considered 116 galaxy clusters from the original CHEX-MATE sample, after excluding PSZ2 G028.63+50.15 and PSZ2 G283.91+73.87 because of severe contamination from nearby systems. PSZ2 G028.63+50.15, at $z=0.0916$, shows a complex morphology and is affected by the presence of a background cluster at $z=0.38$ \citep{Schellenberger:2022}. PSZ2 G283.91+73.87 is projected onto the extended emission of the Virgo Cluster and is therefore strongly contaminated by its outskirts \citep{Bartalucci:2023}.

We used the \XMM X-ray images produced by \citet{Bartalucci:2023}, to which we refer for a complete description of the data reduction and image-production procedure. Briefly, the photon-count images were extracted in the $0.7$--$1.2{\rm keV}$ energy band after standard preprocessing of the event files, flare filtering, particle-background filtering, and point-source identification, performed with the Extended Science Analysis System \citep[ESAS\footnote{\url{https://www.cosmos.esa.int/web/xmm-newton/xmm-esas}};][]{Snowden:2008}, version 16.1. The $0.7-1.2$ keV band was selected to maximise the source to background ratio and minimise systematic uncertainties associated with EPIC background subtraction \citep{Campitiello:2022,Bartalucci:2023}.

\subsection{The300 sample and the mock \XMM maps}\label{sec:Mock}
To calibrate the morphological indicators and compare the results with numerical expectations, we also analysed synthetic galaxy clusters from \thethree hydrodynamical simulations \citep{Cui:2018}. \thethree consists of 324 re-simulated regions, each with a radius of $15\,h^{-1},{\rm Mpc}$, extracted from the parent large-volume dark-matter-only MultiDark-Planck2 simulation\footnote{\url{https://www.cosmosim.org/metadata/mdpl2/}} \citep{Klypin:2016}. Among the different hydrodynamical simulation suites provided by \thethree collaboration, we used the results obtained with {\sc gadget-x}. This simulation includes several baryonic physics prescriptions, such as radiative cooling, star formation, black hole (BH) growth, and active galactic nuclei (AGN) feedback, implemented similarly to \citet[][for more details see also \citeay{Cui:2018}]{Rasia:2015}.

\begin{figure}
\centering
\includegraphics[width=0.47\textwidth]{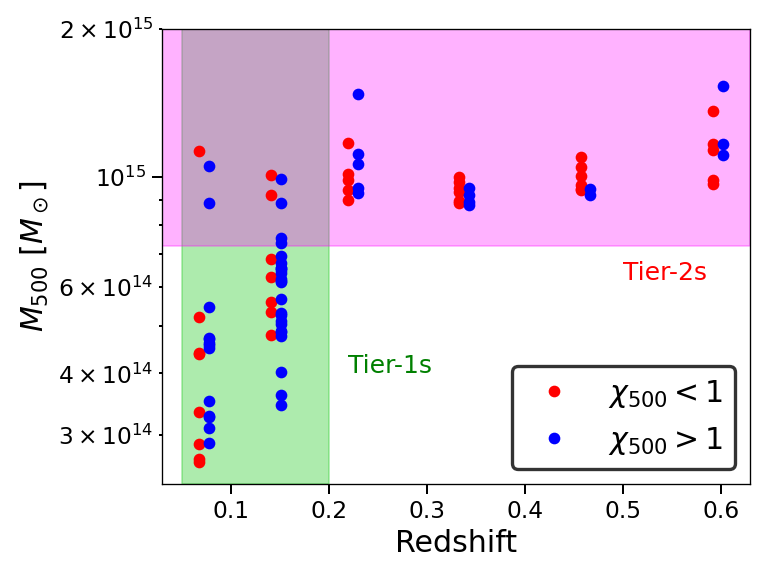}
\caption{Distribution in the $M_{500}-z$ plane of \thethree cluster sample. The green and magenta areas reproduce the Tier-1s and Tier-2s regions. Here, points with the same redshift are slightly shifted to avoid overlapping. Clusters are classified according to a simple binary scheme as either relaxed (blue points) or disturbed (red points).}
\label{fig:Masses_distrib}
\end{figure}

To build a synthetic sample representative of the observed CHEX-MATE clusters, we selected simulated systems according to the CHEX-MATE mass and redshift selection function. The resulting simulated sample consists of 84 clusters (hereafter denoted as \thethree cluster sample) with masses  between $2.6< M_{500}/10^{14} M_{\odot}<15$, multiplied by a factor of 1.2 to account for an average hydrostatic mass bias of $20\%$ \citep{Planck:2014}, and redshift in the range $0.07<z<0.59$ (considering six different redshift snapshots). 
The simulated sample was selected to reproduce the mass and redshift distribution of CHEX-MATE. No explicit matching in X-ray luminosity, flux, or concentration was imposed. Previous comparisons between CHEX-MATE and \thethree\ have shown broad agreement for several X-ray morphological indicators, although simulated clusters tend to exhibit higher X-ray concentrations than observed systems, possibly related to the treatment of AGN feedback \citep{Campitiello:2022}.
In Fig.~\ref{fig:Masses_distrib}, we show the mass--redshift distribuiton of \thethree sample.  As for the observed sample, the simulated clusters are divided into two tiers, Tier-1s and Tier-2s (where the suffix `s' denotes simulated systems). In the figure, blue and red markers indicate relaxed and disturbed clusters, respectively, as defined through the relaxation parameter $\chi_{500}$ introduced in Sect.~\ref{sec:DSI}.

\begin{figure}
     \centering
    \subfigure{\includegraphics[width=0.24\textwidth]{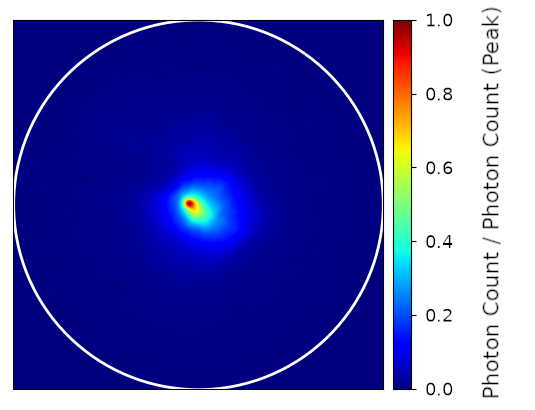}} 
    \subfigure{\includegraphics[width=0.24\textwidth]{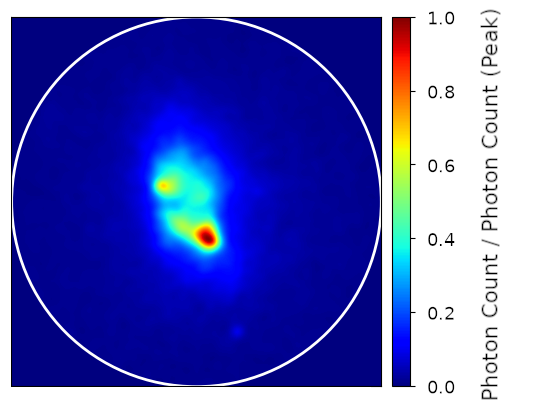}} \\
    \subfigure{\includegraphics[width=0.24\textwidth]{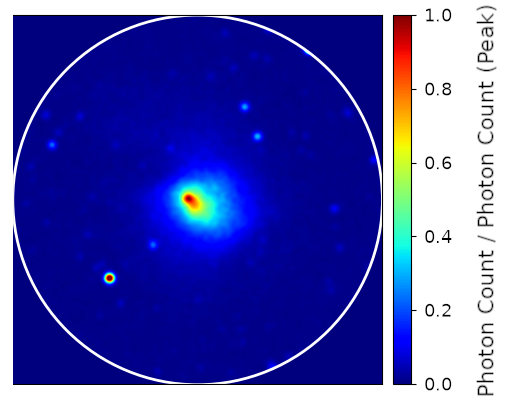}} 
    \subfigure{\includegraphics[width=0.24\textwidth]{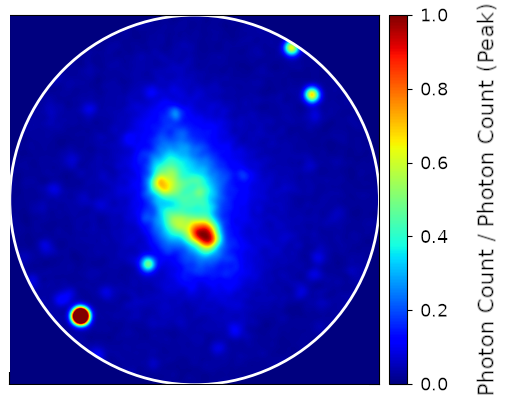}} 
    \caption{\XMM-like maps of clusters CL0214 at $z=0.07$ and CL0188 at $z=0.14$ without (top panels) and with point-like sources (bottom panels). White circle corresponds to $R_{500}$ (0.98 Mpc for CL0214 and 1.20 Mpc for CL0188).}
    \label{fig:linear_maps}
\end{figure}

For the morphological analysis on the synthetic clusters, mock X-ray maps in the soft [0.5-2] keV energy band\footnote{This energy band differs from the 0.7–1.2 keV range adopted for the observed CHEX-MATE images. This difference is due to the use of a pre-existing simulation pipeline developed for \citealt{Bartalucci:2023} and \citealt{Veronesi:2025}. However,the subsequent normalisation of the maps removes the dependence on the overall surface-brightness amplitude.} were generated following the procedure described in \citet{Bartalucci:2023} and \citet{Veronesi:2025}. In particular, emission-measure maps were produced for each cluster along 40 different lines of sight, as shown in Fig.~3 of \citet{Veronesi:2025}, enabling a systematic investigation of projection-induced variations. 
Therefore, our dataset consists of 3360 projected emission-measure images, covering a $3R_{500} \times 3R_{500}$ region from the emission measure peak and sampled on a uniform 1200$\times$1200 pixel grid. 
The emission measure maps were then converted in photon count rate maps using the \XMM\ EPIC-pn instrumental response. Specifically, the emission-measure-to-count-rate conversion was performed using the pn conversion routine described in \cite{Veronesi:2025} and in Sect.~4.1 of \citet{Bartalucci:2023}.
Briefly, a sky background was added to match as closely as possible a typical X-ray observation including a non-uniform sky background with variation of the order of $3\%$ on a scale of $\sim 2.6\arcmin$ and calibration uncertainties errors of $\sim 5\%$ folded in the vignetting correction. Point sources (PS) were also injected in \thethree image dataset using a source catalogue. 
\footnote{We used the AGN catalogue produced by N. Clerc distributed among the SIXTE example source files (\url{https://www.sternwarte.uni-erlangen.de/sixte/example-source-files/}). It contains sources spanning the redshift range 0 < z < 5 and the luminosity range $42<\log_{10}(L_{X,0.5-2{\rm keV}})<48$. The sources are placed according to a uniform random spatial distribution.} 
Since our aim is to test the robustness of the ZP-based morphological indicator (Sect.~\ref{sec:ZP}) against a realistic level of unmasked point-source contamination, rather than to model the cluster AGN population in detail, the sources are uniformly distributed on the sky.
Finally, the count-rate maps were multiplied by exposure maps of $40$ ks to reach, on average, the typical signal-to-noise ratio of the CHEX-MATE observations \citep{CHEXMATE:2021}, and smoothed with a $10\arcsec$ FWHM Gaussian kernel, an average value to mimic the \XMM off-axis degradation of the PSF. An example of the maps generated through this process is shown for two representative clusters at different redshifts in Fig.~\ref{fig:linear_maps}, with and without PSs. For the morphological analysis, we re-centred each map on the X-ray centroid, normalised it to the value measured at this position, and considered only the region within a circular aperture of radius $R_{500}$.

\section{Dynamical state parameter}\label{sec:DSI}

Morphological indicators are generally defined as quantities measured on projected maps of the ICM. By contrast, in hydrodynamical simulations the dynamical state of galaxy clusters is often characterised using three-dimensional information from the simulated particle distribution, which is not directly accessible to observers. Projected morphological proxies are therefore sensitive to observational and geometrical effects, in particular projection, and do not necessarily provide a unique mapping to the intrinsic dynamical state of the cluster. Furthermore, the concept of dynamical state is itself not uniquely defined, as it depends on the tracer adopted. For example, \citet{Haggar:2024} showed that different indicators capture different aspects of relaxation, such as substructure accretion history, merger activity, and degree of virialisation.

In this work, we adopt the dynamical-state classification for the simulated sample based on the relaxation parameter $\chi$, introduced by \citet{Haggar:2020} and defined as in \citet{DeLuca:2021}:
\begin{equation}\label{Chi_DL}
\chi_{500} = \sqrt{\frac{2}{\left(\frac{\Delta_r}{0.1}\right)^2 +  \left(\frac{f_s}{0.1}\right)^2}},
\end{equation}
where $\Delta_r$ and $f_s$ denote the centre-of-mass offset \citep{Crone:1996,Thomas:1998} and the subhalo mass fraction \citep{Meneghetti:2014,Biffi:2016}, respectively. With this definition, larger values of $\chi_{500}$ correspond to more dynamically relaxed systems. Since both indicators are normalised to the reference value 0.1, a binary classification could be also defined by identifying clusters with $\chi_{500}>1$ as relaxed and those with $\chi_{500}<1$ as disturbed.    
    
\begin{figure}
\centering
\includegraphics[width=0.47\textwidth]{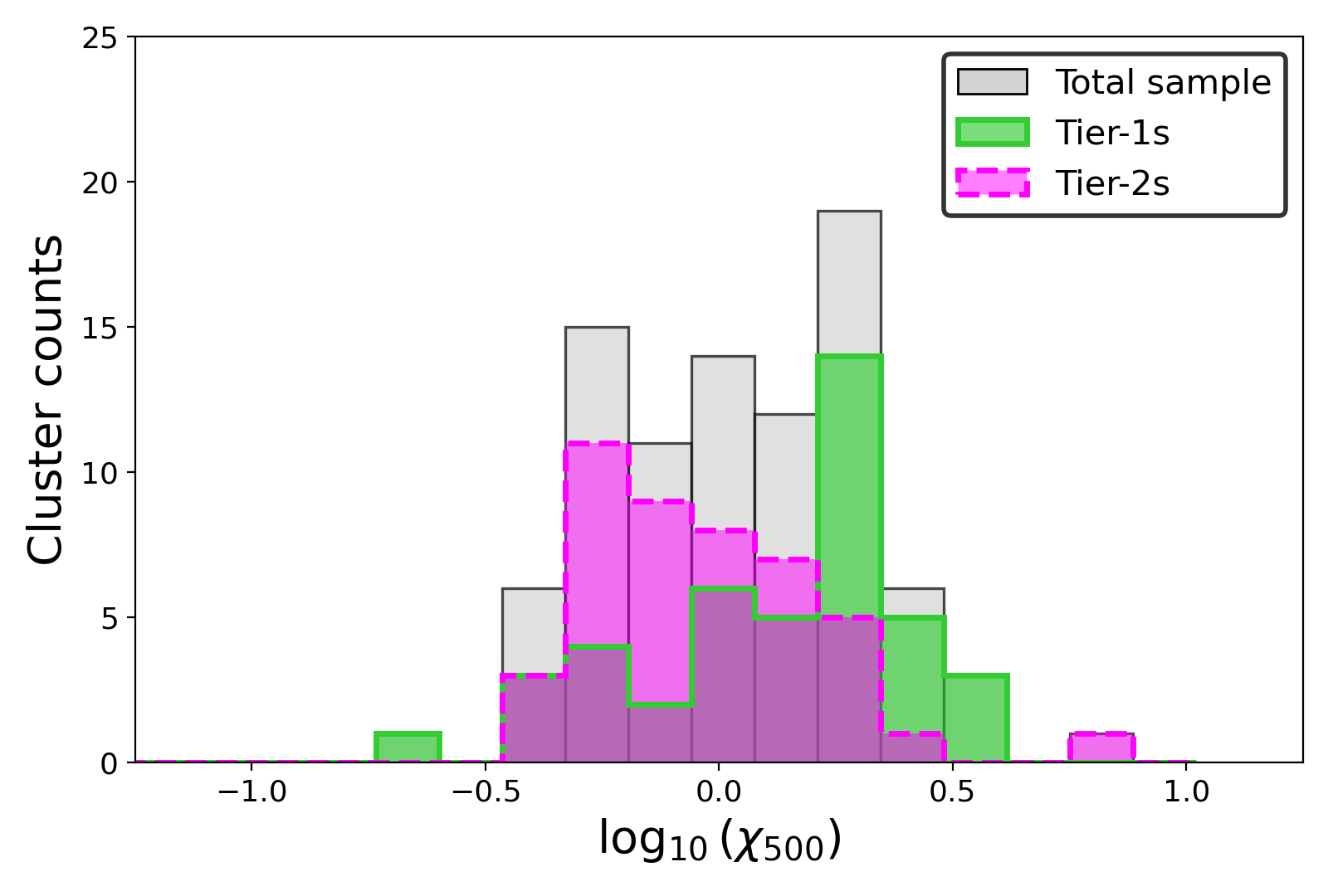}
\caption{Distribution of the relaxation parameter, $\log_{10}(\chi_{500})$, for \thethree cluster sample. The clusters are divided following the thresholds for the Tiers as in the CHEX-MATE sample: Tier-1s and Tier-2s objects, as shown in green and fuchsia, respectively, while the total sample in gray.}
\label{fig:Chis}
\end{figure}

In Fig.~\ref{fig:Chis}, we show the distribution of $\chi_{500}$ for \thethree sample. The distribution is not bimodal and does not show a clear dominance of either relaxed or disturbed systems, with a median value and 16th--84th percentile range of $\log_{10}(\chi_{500})=0.04^{+0.31}_{-0.24}$. When the two simulated tier subsamples are considered separately, Tier-1s systems show, on average, higher values of the relaxation parameter, $\log_{10}(\chi_{500})=0.22^{+0.11}_{-0.39}$, than Tier-2s systems, for which $\log_{10}(\chi_{500})=-0.07^{+0.28}_{-0.18}$. 
This difference likely reflects, at least in part, the different selection functions of the two tiers, with Tier-1s preferentially selecting lower-redshift systems. Their median redshifts, $z_{\rm med}=0.1318$ and $0.3634$ for Tier-1s and Tier-2s, respectively, correspond to a difference of approximately $3 Gyr$ in lookback time, which may contribute to the more relaxed dynamical state of Tier-1s, although individual cluster evolution also depends on merger and accretion histories

\section{Zernike polinomials: definition and calibration}\label{sec:ZP}

\subsection{The Zernike polynomials indicator}\label{sec:ZPI}  
The Zernike Polynomials are a complete orthogonal basis on an unitary disk, which make them a flexible mathematical tool to model 2D fields within circular apertures \citep{Zernike:1934}. They have broad research applications. As an example, in adaptive optics they are widely used to analyse wavefront distortions due to atmospheric fluctuations \citep{Noll:1976}. 

ZPs are defined in polar coordinates $(\rho, \theta)$, where $\rho\in[0,1]$ is the normalized radius and $\theta\in[0,2\pi]$ is the polar angle. Among the various definitions of the polynomials (see the review of \citeay{Niu:2022}), we follow the indexing and normalization scheme introduced by \cite{Noll:1976}, which we recall here for the reader's convenience:
\begin{equation}\label{ZPs}
    \begin{cases}
        Z_n^m(\rho,\theta)= N_n^m R_n^m(\rho)\cos(m\theta)\\
        Z_n^{-m}(\rho,\theta)= N_n^m R_n^m(\rho)\sin(m\theta),
    \end{cases}
\end{equation}
where $n$ is the polynomial order, $m$ is the azimuthal frequency, $R_n^m(\rho)$ is the radial term defined as
\begin{equation}
    R_n^m(\rho) = \sum_{s=0}^{(n-m)/2}\frac{(-1)^s(n-s)!}{s!\left(\frac{n+m}{2}-s \right)! \left(\frac{n-m}{2}-s \right)!}\rho^{n-2s},
\end{equation}
and $N_n^m$ is a normalization factor expressed as:
\begin{equation}
   N_n^m=\sqrt{\frac{2(n+1)}{1+\delta_{m0}}},
\end{equation}
where $\delta_{m0}$ is the Kronecker delta function.
The normalized ZPs satisfy the orthogonality relation:
\begin{equation}
    \int_0^{2\pi}\int_0^{1}Z_n^m(\rho,\theta)Z_{n'}^{m'}(\rho,\theta)\rho d\rho d\theta = \pi\delta_{nn'}\delta_{mm'}.
\end{equation} 

Given the order $n$, the number of linearly independent polynomials is $(n+1)(n+2)/2$.
The indices $n$ and $m$ are non-negative integers that satisfy the relations $n-m\geq 0$ and $n-m = \text{even}$.

The mock maps are initially centred on the peak of the X-ray surface brightness distribution. The photon-count-rate centroid is then computed within an aperture of radius $R_{500}$, and the maps are recentered on this position. After normalization to the peak value, the resulting field, $X(\rho,\theta)$, is decomposed into ZPs over a circular aperture of radius $R_{500}$:

\begin{equation}\label{phi}
    X(\rho,\theta) = \sum_{n=0}^\infty \sum_{m=0}^n c_{nm}Z_n^m(\rho,\theta)
\end{equation}
where the coefficients $c_{nm}$ are computed as
\begin{equation}\label{c_nm}
    c_{nm} = \frac{1}{\pi} \int_0^{2\pi}\int_0^{1}X(\rho,\theta)Z_n^m(\rho,\theta)\rho d\rho d\theta.
\end{equation}
Morphological information is encoded including the more relevant coefficients in a single indicator, $\mathcal{C}$, as in the following:
\begin{equation}\label{C}
    \mathcal{C}(n,\alpha) = \sum_{n,m\neq0} |c_{nm}|^{\alpha}.
\end{equation}
Coefficients with $m=0$ are excluded from the definition of $\mathcal{C}$, since circularly symmetric components contribute little to the discrimination between different cluster morphologies.
Since the Zernike decomposition is performed on normalised X-ray maps, $\mathcal{C}$ is insensitive to an overall multiplicative rescaling of the surface brightness. Nevertheless, indirect dependencies on cluster properties, such as X-ray luminosity, mass, or redshift, may arise through variations in the intrinsic morphology or the statistical quality of the images. The robustness of $\mathcal{C}$ against variations in angular sampling and aperture size is discussed in Section \ref{sec:dependences} and Appendices \ref{AppC} and \ref{AppD}.
Here, the power $\alpha$, differently from the prescription of $\mathcal{C}$ in \cite{Capalbo:2021} and \cite{Capalbo:2025} where it was fixed to 0.5, has to be calibrated to get the best match with the underlying dynamical state of \thethree clusters, as described in Section~\ref{sec:ZP}. The maximum polynomial order $n$ is also optimized for the specific case of CHEX-MATE images, so that the modeling is sensitive only to the interesting features inside the considered aperture. Note that the values of $\alpha$ and $n$ used to model X-ray emission maps may differ from those selected in the case of tSZ maps. In fact, the ICM emission (X-ray) and scattering (tSZ) distributions involve different spatial scales mainly because of their different dependence on the gas density.
Differently from other morphological indicators, $\mathcal{C}$ enables a multi-scale characterization of the cluster morphology, since the level of detail included in the decomposition of $X(\rho,\theta)$ can be controlled through the maximum polynomial order $n$ (see Section~\ref{sec:ZP}). Nevertheless, as already noted in \cite{Capalbo:2021}, the purpose of the decomposition is not to reproduce all the details of the map, but to capture the morphological information that is most relevant to the cluster dynamical state.

We recall that ZPs have already been applied to X-ray images but to study the ICM turbulence in X-COP galaxy clusters \citep{Dupourque:2023}.

\subsection{Calibration of $\mathcal{C}$ with $\chi_{500}$}\label{sec:calib}
Our goal is to apply ZPs on CHEX-MATE maps to catch the relevant morphological features and, eventually, to infer the dynamical state of the clusters. We make use of the \thethree sample as it offers realistic simulations of galaxy clusters, with the added advantage of providing the relaxation parameter for each corresponding cluster.
The maps, generated as described in Section~\ref{sec:Mock}, are modeled with ZPs at different orders $n$, always within a radius aperture $R_{500}$.
As in our previous works (see \citeay{Capalbo:2025}), the fit procedure is implemented using a custom Python code, which includes a proper library (POPPY5 
\footnote{\href{https://pypi.org/project/poppy/}{https://pypi.org/project/poppy/}}, 
\citeay{Perrin:2012}) for ZPs calculation.

\begin{figure}
     \centering
    \subfigure[][Original mock X-ray map]{\includegraphics[width=0.23\textwidth]{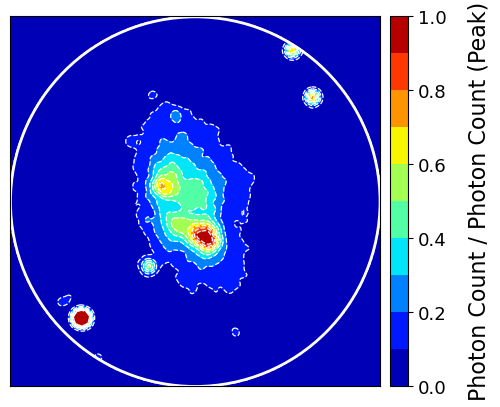}} 
    \subfigure[][ZP map with $n = 7$]{\includegraphics[width=0.237\textwidth]{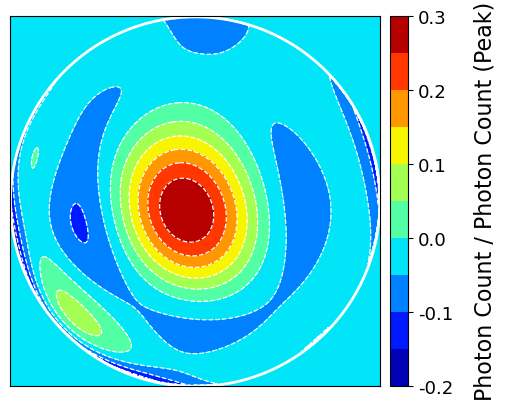}} \\
    \subfigure[][ZP map with $n = 18$]{\includegraphics[width=0.23\textwidth]{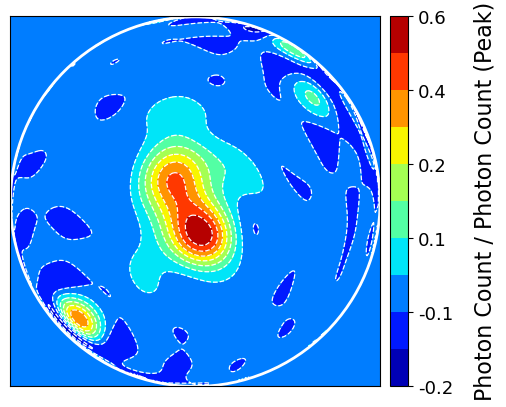}} 
    \subfigure[][ZP map with $n = 29$]{\includegraphics[width=0.23\textwidth]{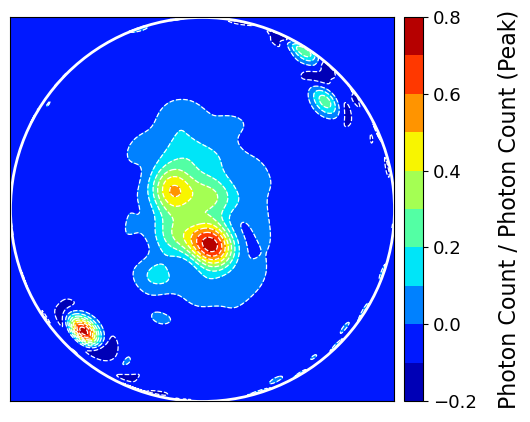}} 
    \caption{Example of a mock X-ray map modelled with different ZP orders. Panel (a) shows the X-ray image of \thethree cluster CL0188. Three different Zernike maps are generated with different polynomial orders, i.e., $n = 7$  (b), $n = 18$ (c) and $n = 29$ (d). The white circles correspond to $R_{500}$.}
    \label{fig:fit_maps}
\end{figure}

As the number of polynomials order, $n$, increases, the reconstruction progressively captures finer details of the original cluster morphology. As an example, panel (a) of Fig.~\ref{fig:fit_maps} displays the mock X-ray image of CL0188, one of the \thethree\ clusters at $z=0.14$ with $R_{500}=1.20$ Mpc.
This is a disturbed object with $\log_{10}(\chi_{500}) = -0.42$.
In the other 3 panels, it is evident how the image is only poorly reproduced with a ZP map with a low order, $n=7$, while the bimodal structure, present in the original map, begins to become clearer by increasing $n$ up to 18 or, even better, to 29. Moreover, it is clear that as $n$ increases, the impact of the sources can no longer be neglected.
However, the primary aim of our analysis is to construct a tailored indicator, $\mathcal{C}(n,\alpha)$, that maximizes its correlation with $\chi_{500}$, without necessarily reproducing the original map exactly. 

The calibration of the relation linking the morphological parameter $\mathcal{C}$ and the indicator of the dynamical state $\chi_{500}$ is carried out through the optimization of the following linear correlation:
\begin{equation}\label{CvsChi}
    \mathcal{C}(n,\alpha) = A\, \log_{10}(\chi_{500}) + B.
\end{equation}
As a first step, the analysis was performed on mock X-ray maps with no point-source contamination, representing an idealized best-case scenario. The detailed results are presented in Appendix~\ref{AppA}.

The analysis was then repeated on mock maps containing a realistic distribution of point sources, thereby mimicking the most challenging observational conditions, where no point-source subtraction is performed. This approach allows us to assess the robustness of the $\mathcal{C}$ indicator under different observational conditions, and to verify that it is not biased by point-source contamination in real maps or by the incomplete detection and removal of such sources.

\begin{figure}
\centering
\includegraphics[width=0.48\textwidth]{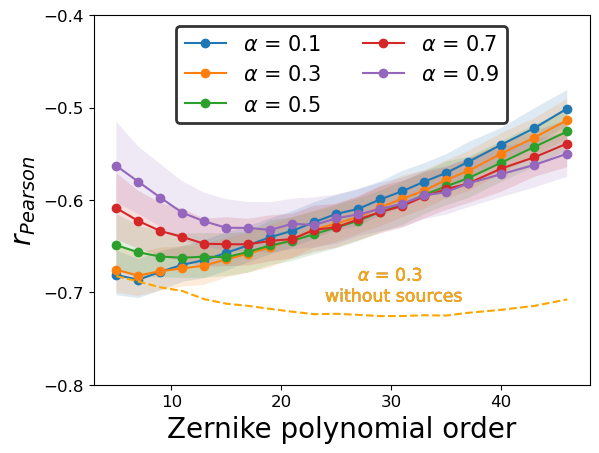}
\caption{Linear correlation values between $\mathcal{C}$ and $\log_{10}(\chi_{500})$ at different $\alpha$, as in the legend, and $n$ values in the x-axis in the case of maps with a non-uniform PS distribution. The points are the median values of correlation distributions while the colored shaded regions enclose the 16th and 84th percentiles. The best case with $\alpha = 0.3$ for maps without PSs is also shown, as an orange dashed line, for comparison}.
\label{fig:r_vs_alpha2}
\end{figure}

We generate 1000 samples, each containing 84 clusters. For each cluster one of the 40 available projections is randomly selected, and the corresponding $\mathcal{C}$ value is calculated. In this way we are able to obtain from the fit of each sample, as in Eq.~\eqref{CvsChi}, the slope $A$, the offset $B$ and the related correlation $r_{Pearson}$ between $\mathcal{C}$ and $\log_{10}(\chi_{500})$. 
The median values and the 16th and 84th percentiles of the correlation are plotted in Fig.~\ref{fig:r_vs_alpha2} for different order, $n$, and power, $\alpha$, values. 

Although the maximum absolute correlation is obtained for $n=7$ and $\alpha=0.1$, the improvement with respect to $\alpha=0.3$ is marginal. We therefore adopt $\alpha=0.3$ for consistency with the analysis performed without PS contamination (see Appendix~\ref{AppA}). This choice yields $r_{\mathrm{Pearson}}=-0.68\pm0.02$, with a corresponding null-hypothesis $p$-value of $\sim10^{-13}$. Using these parameters, a first calibration of the indicator is derived:

\begin{equation}\label{CvsChi_conPS}
    \mathcal{C}(n=7,\alpha=0.3) = 4.16^{+0.05}_{-0.06} + (-3.93^{+0.21}_{-0.21})\cdot \log_{10}(\chi_{500}).
\end{equation}

\begin{figure}
\centering
\includegraphics[width=0.47\textwidth]{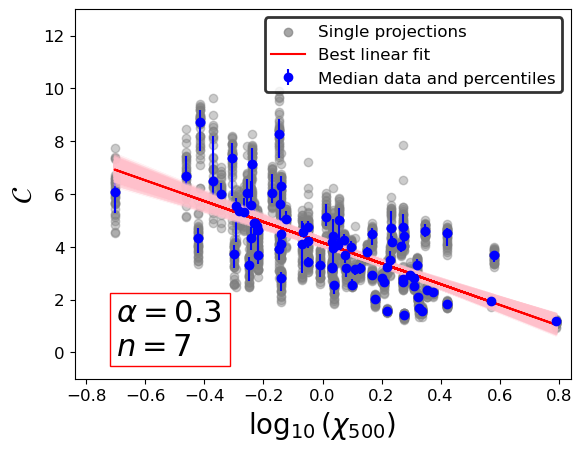}
\caption{Relation between $\mathcal{C}$ and $\log_{10}(\chi_{500})$ for \thethree\ image dataset in the presence of PS contamination. Gray points correspond to individual cluster projections. Blue points show the median value for each cluster, with error bars indicating the 16th and 84th percentiles of the projection distribution. The solid red line represents the best-fitting linear relation obtained from the median slope and intercept of the bootstrap distributions ($\alpha=0.3$, $n=7$). The shaded region indicates the uncertainty associated with the best-fitting relation.}
\label{fig:CvsChi2}
\end{figure}

The best-fit line between $\mathcal{C}$ and $\log_{10}(\chi_{500})$ is shown in Fig.~\ref{fig:CvsChi2} as a solid red line, with the corresponding uncertainty interval indicated by the shaded region. Gray dots represent the 40 individual projections of each cluster, while blue dots show their respective median values.

In this fitting procedure, we consider two main source of uncertainty associated to $\mathcal{C}$, i) variations among different lines of sight (LOS) of the same cluster, and (ii) Poisson statistical noise associated with photon-counting fluctuations in the X-ray maps. The projection effect, to which all morphological parameters are subject, strictly related to the cluster dynamical state. The resulting uncertainty on $\mathcal{C}$ decreases from $\sim 10\%$ to $\sim 5\%$ with increasing relaxation parameter. As discussed in Appendix~\ref{AppB}, relaxed clusters are more isotropic and therefore their images are less sensitive to the specific LOS. To evaluate the contribution of Poisson statistical noise, we selected a subsample including the six most relaxed and six most disturbed clusters, together with two systems with intermediate relaxation states. For each map, 300 Poisson noise realizations were generated. The resulting uncertainty on $\mathcal{C}$ was evaluated for each cluster, yielding a relative error below $3\%$ regardless of the cluster dynamical state.

\subsection{Stability of $\mathcal{C}$ with the aperture}
\label{sec:dependences}

As for all morphological indicators, the ZPs may be sensitive to the explored aperture, since changes in the aperture size can modify the cluster morphology and the corresponding image features, potentially affecting the estimate of $\mathcal{C}$. We therefore investigated the impact of both the image sampling and the uncertainty in the adopted aperture size on the robustness of the $\mathcal{C}$ estimate.
 
 While the instrumental resolution ($i.e.$ $\theta_{FWHM}$) remains fixed, the apparent angular size of a cluster, quantified by $\theta_{500}$, changes with redshift. Consequently, the number of independent resolution elements enclosed within the aperture varies, could potentially affect the estimate of $\mathcal{C}$. Appendix~\ref{AppC} shows the stability of  $\mathcal{C}$ values against variations in the sampling. For each cluster in \thethree sample, mock observations are generated by artificially placing the system at different redshifts, spanning the same range covered by the CHEX-MATE clusters.
  
  Similarly, to account for the uncertanties in $R_{500}$, and consequently in $\theta_{500}$, we intentionally varied the adopted aperture size to quantify their impact on the estimate of $\mathcal{C}$.
Variations of $\pm5\%$ in $R_{500}$ yield a median $\Delta = |\log_{10}(\chi_{R_{500}\pm5\%})-\log_{10}(\chi_{R_{500}})| \sim 0.00$, with interquartile ranges (IQRs) of $0.02$–$0.03$. The corresponding analysis, including variations up to $\pm10\%$, is reported in Appendix~\ref{AppD}.
 
\section{Results}\label{sec:Results}
\subsection {Dynamical State characterisation of CHEX-MATE Clusters}
\label{CHEX_app}
Having calibrated the $\mathcal{C}(n,\alpha)$ indicator on simulated clusters, we next apply the method to the real X-ray images of the CHEX-MATE sample.

The maps are treated adopting the procedure introduced in Section~\ref{sec:calib}: i) centered on the photon count map centroid, estimated inside an aperture of $R_{500}$, ii) normalized to the value of the centroid and iii) all values above 1 are fixed to 1.
The $R_{500}$ values were derived from the \planck  PSZ2 masses (see \citeay{Planck:2016}).
We first estimate for each cluster the indicator $\mathcal{C}(7,0.3)$ and, by adopting the inverted relation in Eq.~\eqref{CvsChi_conPS}, we derive a continuous dynamical state classification of CHEX-MATE clusters with the corresponding relaxation parameter. 

In Table~\ref{final_table}  
we report, for each cluster, $\mathcal{C}$ resulting from ZPs modeling and the derived relaxation parameter, $\log_{10}(\chi_{500})$. The uncertainties reported for $\mathcal{C}$, and consequently propagated to $\log_{10}(\chi_{500})$, include noise and projection effects estimated on synthetic clusters from \thethree sample (see Appendix~\ref{AppB} and Fig.~\ref{fig:relative_error}).

\begin{figure}[t!]
     \centering
    \subfigure[PSZ2G277.76-51.74]{\includegraphics[width=0.42\textwidth]{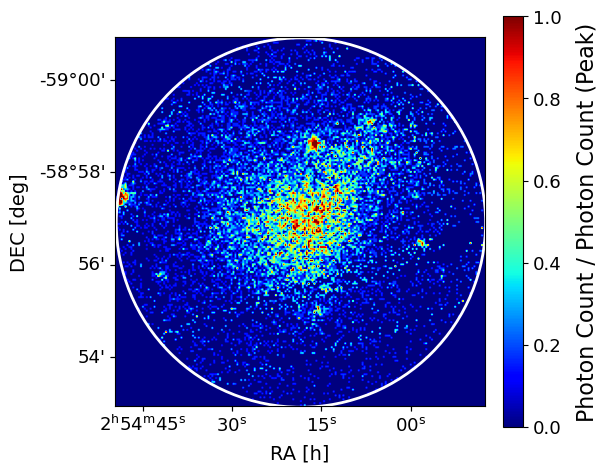}} 
     \vspace{-8pt}
    \subfigure[PSZ2G083.86+85.09]{\includegraphics[width=0.42\textwidth]{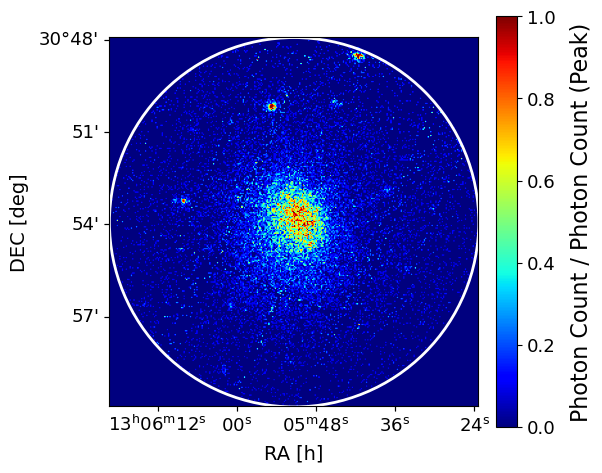}}
     \vspace{-8pt}
    \subfigure[PSZ2G021.10+33.24]{\includegraphics[width=0.42\textwidth]{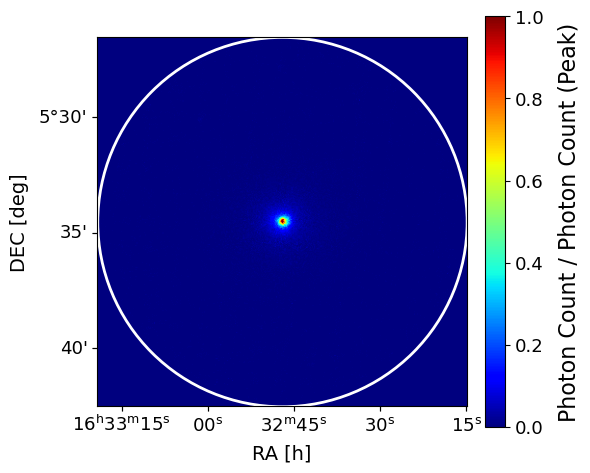}} 
    \caption{Examples of dynamical state classification through ZPs. 
    Panel (a): PSZ2G277.76-51.74, the most dynamically disturbed cluster of the sample with $\log_{10}(\chi_{500})=-0.98^{+0.12}_{-0.13}$. Panel (b): PSZ2G083.86+85.09, an intermediate relaxation status with $\log_{10}(\chi_{500})=0.07^{+0.06}_{-0.06}$. 
    Panel (c): PSZ2G021.10+33.24, the most dynamically relaxed cluster in our classification with $\log_{10}(\chi_{500})=0.74^{+0.03}_{-0.03}$. The white circles correspond to $R_{500}$. 
    }
        \label{fig:DRM}
\end{figure}

The ZPs classification catches the relaxation status of each cluster. As an example, 3 peculiar objects, classified through our ranking approach, are shown in Fig.~\ref{fig:DRM}.
PSZ2G021.10+33.24 is considered the most relaxed object in the sample. A symmetrical circular shape explains the lowest value of $\mathcal{C}$, around $1.22^{+0.07}_{-0.07}$, corresponding to $\log_{10}(\chi_{500})=0.74^{+0.03}_{-0.03}$. 
Cluster PSZ2G277.76-51.74 instead is ranked as the most disturbed object. It has complex morphological features modeled with $\mathcal{C}=8.01^{+0.47}_{-0.47}$ and $\log_{10}(\chi_{500})=-0.98^{+0.12}_{-0.13}$, clearly a lower value than the previous cluster. Also an intermediate case, the cluster PSZ2G083.86+85.09 with $\mathcal{C}=3.88^{+0.25}_{-0.25}$ and $\log_{10}(\chi_{500})=0.07^{+0.06}_{-0.06}$ is shown.

\subsection{Correlation with cluster properties and subsample comparison}
\begin{figure}
\centering
\includegraphics[width=0.47\textwidth]{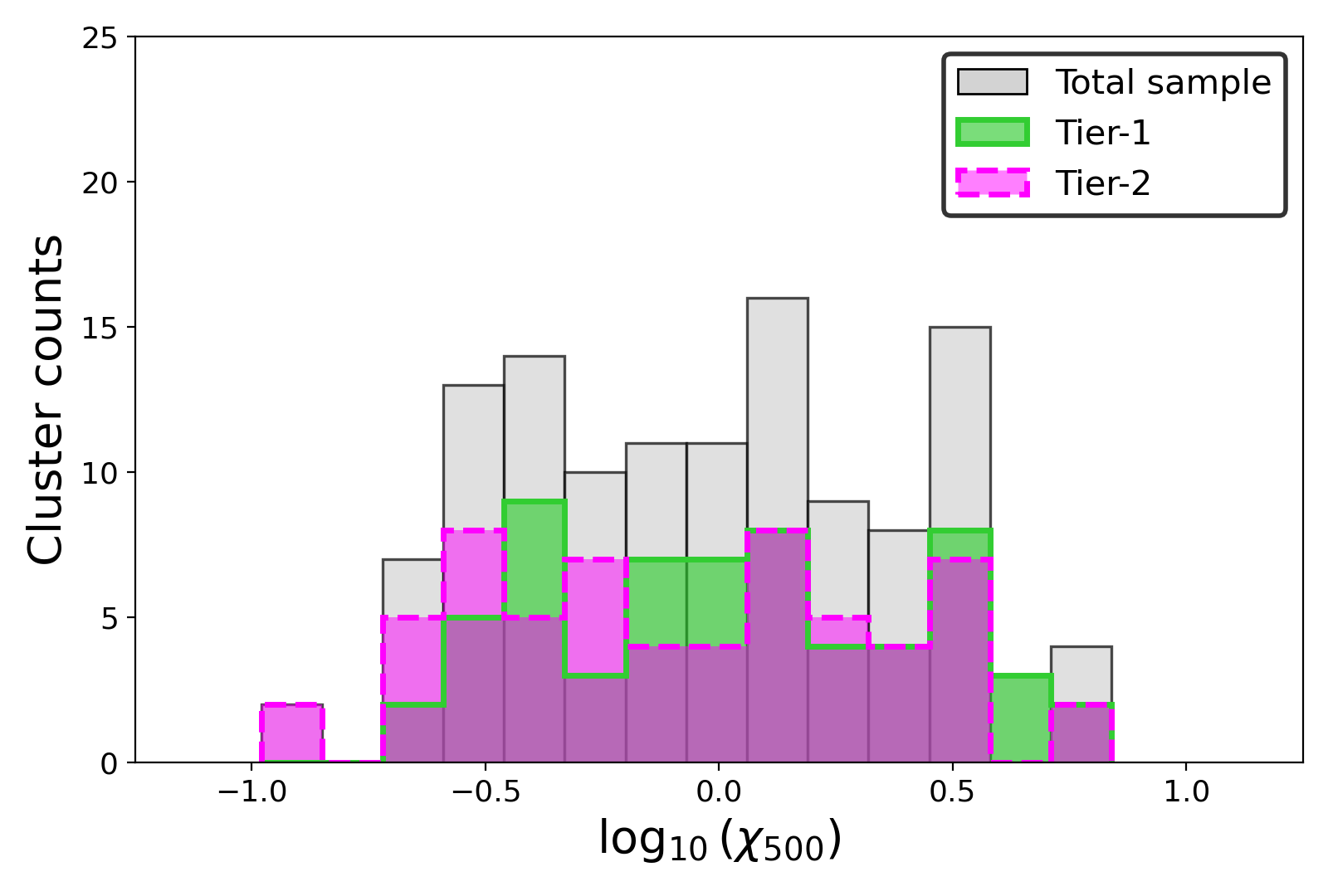}
\caption{Distribution of the relaxation parameter, $\log_{10}(\chi_{500})$, in the two Tiers of CHEX-MATE sample: Tier-1 (green), Tier-2 (magenta) and the total sample (gray).}
\label{fig:CHXChis}
\end{figure}

In Fig.~\ref{fig:CHXChis}, we show the distribution of the $\chi_{500}$ values derived for the observed CHEX-MATE sample. As for the simulated sample, the overall CHEX-MATE distribution is not dominated by either relaxed or disturbed systems, although it is broader ($\log_{10}(\chi_{500})=-0.03_{-0.47}^{+0.44}$) with respect to \thethree.A Kolmogorov–Smirnov (KS) test (KS statistic $=0.17$, $p$-value $=0.33$) does not show statistically significant differences between the Tier-1 ($\log_{10}(\chi_{500})=-0.02_{-0.37}^{+0.48}$) and Tier-2 ($\log_{10}(\chi_{500})=-0.11_{-0.54}^{+0.36}$) subsamples, whereas the simulated Tier-1s sample is slightly more populated by relaxed systems. This difference may be related to a possible redshift evolution of the dynamical state, as discussed in Sect.~\ref{sec:DSI}. We therefore investigate possible correlations between $\chi_{500}$ and cluster redshift or mass.
    
\begin{figure}
     \centering
    \subfigure{\includegraphics[width=0.45\textwidth]{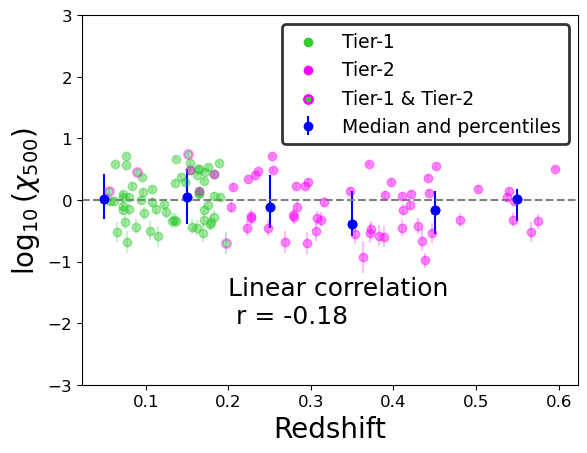}} \\
    \subfigure{\includegraphics[width=0.45\textwidth]{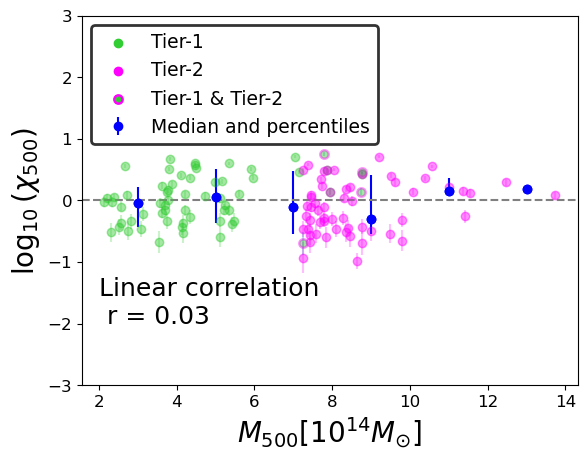}} 
    \caption{ 
    Dynamical state of clusters in the two Tiers as a function of redshift (top panel) and cluster mass $M_{500}$ (bottom panel). Green and magenta points are the clusters from Tier-1 and Tier-2. Green points with magenta borders mark clusters from both the Tiers. Blue points are the median values and percentiles (16th and 84th) of the dynamical state indicator in redshift and mass bins. The value $\log_{10}(\chi_{500})=0$ is shown as a gray dashed line.}
    \label{fig:CHXChivszM}
\end{figure}

In the two panels of Fig.~\ref{fig:CHXChivszM}, we show the distribution of $\chi_{500}$ as a function of cluster redshift (top panel) and mass (bottom panel). We find no statistically significant correlation with cluster mass ($r_{\rm Pearson}=0.03$ and $p\text{-value}=0.73$). Conversely, $\chi_{500}$ shows a weak anti-correlation with redshift, but with marginal statistical significance ($r_{\rm Pearson}=-0.18$ and $p\text{-value}=0.05$). These trends are also confirmed if we group clusters in redshift or mass bins (the blue points in the figure).

The presence of a dependence of clusters dynamical state with redshift and mass is a topic still under discussion. Among the first studies of dynamical state evolution, \cite{Jeltema:2005}, by applying power ratios on Chandra X-ray images of 40 clusters up to redshift $z\sim1$, showed that high redshift objects were following an expected hierarchical evolution with more substructures than low redshift clusters. 
However, power ratios are sensitive to the statistical quality of X-ray images, particularly in the low-count regime, which may affect morphological measurements of high-redshift clusters. More recent works do not confirm this evolutionary trend.
The main reasons could be the differences in the samples (mass and redshift ranges), in the possible selection due to the considered observational band, in the morphological indicators and in the apertures considered in their estimation. The latest analysis by \cite{Zenteno:2025} on 3946 uniformly X–ray selected clusters from the SRG (Spectrum Roentgen Gamma)/eROSITA first public release shows that the fraction of relaxed clusters appears not to evolve with time and mass. Similarly, the previous study with a new combined indicator, the relaxation score in \cite{Ghiradini:2022}, applied to a more limited sample with 542 clusters in the eROSITA Final Equatorial-Depth Survey (eFEDS), derived that the fraction of relaxed objects does not evolve with redshift. However, after accounting for selection and observational effects, \citet{Sanders2026}, building on the eRASS1 morphological catalogue of \citet{Sanders2025}, find that the concentration of eRASS1 clusters increases with X-ray luminosity and decreases with redshift, consistent with the weak anti-correlation between $\chi_{500}$ and $z$ found in this work. They also show that X-ray selected clusters are more concentrated than SZ-selected ones, highlighting the impact of the selection function on morphological studies.
The lack of a clear correlation between cluster mass and dynamical state was also found by \cite{Bohringer:2010} for the REXCESS sample and by \cite{Lovisari:2017} for the \planck\ ESZ clusters. 
In \cite{Bartalucci:2019} the evolution with redshift is not very significant, a correlation coefficient equal to $-0.2\pm0.1$ close to this work, was found for 75 massive \planck and SPT clusters.

\subsection{Comparison with classical morphological indicators}\label{sec:Comparison}
The morphology of the CHEX-MATE clusters was analysed by \citet{Campitiello:2022} using several indicators, each designed to trace different features and spatial scales. In particular, they applied seven morphological parameters to the X-ray maps: the light concentration, $c$, based on \citet{Santos:2008} but defined using overdensity radii rather than fixed physical apertures; the centroid shift, $w$ \citep{Mohr:1993}; the second- and third-order power ratios, $P_{20}$ and $P_{30}$ \citep{Buote:1995}; the asymmetry, $A$ \citep{Schade:1995}; the smoothness, $S$ \citep{Lotz:2004}; and the ellipticity, $\eta$ \citep{Ventimiglia:2008}. However, since $A$ and $S$ are more strongly affected by the signal-to-noise ratio, while $\eta$ closely follows the behaviour of $P_{20}$, these three parameters were not included in their final classification.

The cluster morphological state was instead summarised through the combined morphological indicator $M$ \citep[e.g.][]{Rasia:2013, Cialone:2018, DeLuca:2021}, defined as the average of the standardised logarithmic values of the selected parameters \citep[see also Eq.~9 in][]{Campitiello:2022}:
\begin{equation}
     M = \frac{1}{N} \sum_{\mathcal{P}} \frac{\log_{10}(\mathcal{P}^{\alpha_{\mathcal{P}}})-<\log_{10}(\mathcal{P}^{\alpha_{\mathcal{P}}})>}{\sigma_{\log_{10}(\mathcal{P}^{\alpha_{\mathcal{P}}})}},
\end{equation}
where the sum is over the selected parameters $\mathcal{P}={c, w, P_{20}, P_{30}}$, $N$ is the number of parameters, and $\alpha_{\mathcal{P}}=-1$ for $c$ and $\alpha_{\mathcal{P}}=1$ otherwise. The indicator therefore combines information from parameters probing both small and large spatial scales and provides a relative ranking of the cluster morphological state. In general, lower values of $M$ are associated with more relaxed systems. 
Like the individual morphological parameters, $M$ does not present a bimodal distribution, allowing a continuous characterization of the dynamical state while combining their complementary morphological information into a single parameter. It is therefore interesting to compare the ZP indicator with respect classical estimators, combined in the single $M$ (listed in column 3 of Table~\ref{final_table}).

\begin{figure}
\centering
\includegraphics[width=0.46\textwidth]{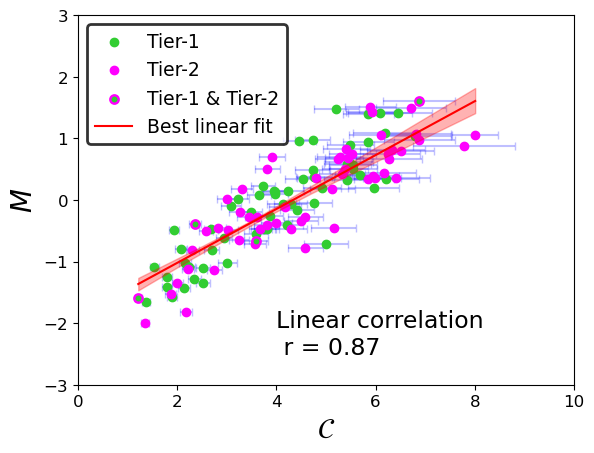}
\caption{Consistency check between the morphological parameter $M$, computed by \protect\cite{Campitiello:2022}, and the $C$ indicator, estimated in this work. The green and magenta points correspond to Tier 1 and Tier 2 objects, respectively. Green points with magenta borders mark clusters from both the Tiers.
The red solid line is the best linear fit for this relation. The red shaded region represents its uncertainty range.
$M$ and $\mathcal{C}$ share a level of linear correlation of 87\%.}
\label{fig:CHXMvsC}
\end{figure}

In Fig.~\ref{fig:CHXMvsC} the parameter $M$ is plotted versus our $\mathcal{C}$ indicator in different colors for the two Tiers. Only uncertainties on $\mathcal{C}$ are shown because errors for $M$ are not reported. The best linear fit for the full sample, shown as a solid red line with the uncertainty range as a red shaded region, is
\begin{equation}
    M = -1.90^{+0.15}_{-0.15} + 0.44^{+0.04}_{-0.04}\cdot \mathcal{C}.
\end{equation}

The scatter plot suggests a good correlation: in fact, the Pearson coefficient measured is $r_{Pearson}=0.87$ with $p\text{-value}\sim10^{-34}$. 
The morphological classification inferred in this work is consistent with the one derived in \cite{Campitiello:2022} using the combined indicator. The ZP indicator alone therefore seems to be able to capture all the relevant characteristics of the image that instead must be collected together by combining several classical indicators.

We have to emphasize that the two works have a different  treatment of point-like sources. In fact, while the $M$ parameter is computed on maps where the detected sources have been masked and the resulting gaps filled through interpolation based on the surrounding pixels, in our case this step was not applied, preferring a blind approach with PS impacts.

For completeness, the correlations between $\mathcal{C}$ and each of the classical morphological indicators entering the definition of $M$ are presented in Appendix~\ref{AppE}. Among these indicators, $C$ shows the strongest correlation with the concentration ($r_{\rm Pearson}=-0.85$), while the correlations with the centroid shift, $P_{20}$ and $P_{30}$ are lower ($r_{\rm Pearson}=0.77$, $0.77$ and $0.71$, respectively). This suggests that $C$ is mostly driven by the presence or absence of a bright, compact core, as expected since the maps are normalised to their central value and the X-ray emission scales with the square of the gas density. However, since the circularly symmetric terms ($m=0$) are excluded from its definition, $C$ traces the departures from symmetry associated with the absence of a cool core rather than the central peak itself. Moreover, the low polynomial order adopted here ($n=7$) makes $C$ mainly sensitive to the large-scale structure within $R_{500}$ rather than to small-scale substructures.

\subsection{X-ray vs SZ comparison}
\begin{figure}
\centering
\includegraphics[width=0.44\textwidth]{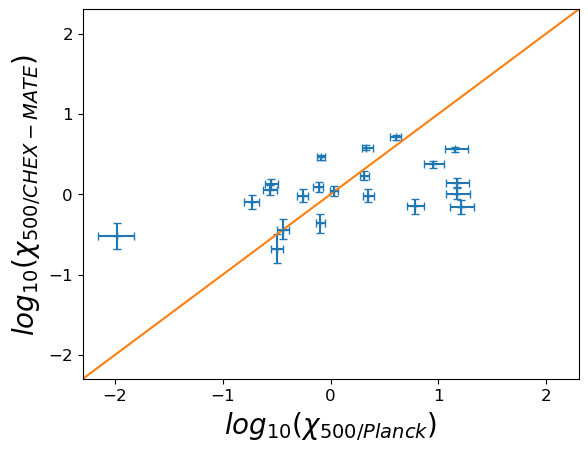}
\caption{Comparison of the relaxation parameters estimated through ZPs for 21 common clusters observed in 2 different spectral bands. $\chi_{500/CHEX-MATE}$ values, calculated in this work for the CHEX-MATE clusters, are plotted versus $\chi_{500/Planck}$ indicators computed on tSZ maps of \emph{Planck}, both in logarithm with base 10. The orange solid line reported in the plot is the identity line.}
\label{fig:planck}
\end{figure}

A subsample of the CHEX-MATE dataset was also investigated with ZPs applied to \planck\ Compton-$y$ maps by \cite{Capalbo:2025}. Due to the limited angular resolution of \planck, only nearby clusters at $z<0.1$ were considered in that study. Of these, 23 are also part of the CHEX-MATE sample. Among them, PSZ2 G028.63+50.15 and PSZ2 G283.91+73.87 are excluded from the present analysis, as already discussed in Section~\ref{sec:CHEX}, leaving a final sample of 21 clusters.
The comparison of the dynamical state classifications obtained for these objects is particularly interesting, as it allows us to assess the consistency of the ZPs approach when applied to images acquired in two different spectral bands. In fact, the relaxation parameter is derived from X-ray band and millimetre wavelength.
All 21 CHEX-MATE objects populate Tier-1. In Table~\ref{final_table2}, we list the cluster, ordered by name, the morphological parameter $M$ computed by \cite{Campitiello:2022}, the relaxation parameter $\chi_{500/Planck}$ inferred by \cite{Capalbo:2025} and $\chi_{500/CHEX-MATE}$ indicators derived in this work. 
The consistency of the two approaches is shown in Fig.~\ref{fig:planck}.  
We observe a mild linear correlation between the two dynamical state rankings, with a Pearson coefficient $r_{Pearson}=0.50 \pm 0.16$. The uncertainty is estimated with a bootstrap resampling over the clusters and cross-checked with a leave-one-out jackknife, which gives a consistent result; the significance, $p\text{-value}=0.02$, is derived from a permutation test. Given the small number of objects in common, we do not remove any cluster a posteriori; we note, however, that the correlation is stable when any single cluster is excluded, with rPearson ranging between $0.39$ and $0.57$.

It is possible to notice how this comparison reveals the presence of some outliers. The differences in the relaxation parameter values, derived from the two spectral bands, are mainly affected by the different capability of the two instruments to accurately recover the relevant morphological features. 

The much larger beam size of  \planck ($\sim$10' FWHM), compared to the $6''$ angular resolution of \XMM, limiting the recovery of small-scale morphological features, resulted in a mild linear correlation between $\mathcal{C}$ and $\log_{10}(\chi_{500})$, $\simeq38\%$, see \cite{Capalbo:2025}. This effect further contributes to the differences between tSZ and X-ray observations, owing to their distinct dependence on the gas density: linear for the tSZ signal and quadratic for the X-ray emission. As a result, X-rays are more sensitive to very bright features, while tSZ is better suited to trace weak diffuse emissions.

\section{Conclusions}\label{sec:Conclu}
After the first applications of ZPs to classify clusters dynamical state on mock tSZ maps of synthetic clusters \citep{Capalbo:2021}, on \planck images of nearby clusters \citep{Capalbo:2025} and, more recently, on NIKA2 LPSZ clusters \citep{Pappalardo:2025}, in this work we start to extend this approach to X-ray images. 
The CHEX-MATE sample is a suitable dataset that collects \XMM images of 118 objects. The sample covers large ranges in mass and redshift and spans different dynamical states, as already studied in \cite{Campitiello:2022} by applying classical morphological indicators.
A number of synthetic clusters are selected from \thethree hydrodynamical simulation, sharing similar mass and redshift ranges to the CHEX-MATE dataset. Observational-like \XMM images of this sample, with and without PSs contamination, were modeled with ZPs within circular apertures with radius equal to $R_{500}$.

We can summarize our main results as follows.
\begin{enumerate}
\item A new morphological indicator, $\mathcal{C}$, is built by summing the coefficients of the most relevant ZPs, selected to ensure the best correlation with the relaxation parameter, $\chi_{500}$, associated to each cluster of \thethree sample. 

\item The best recipe of $\mathcal{C}$ is estimated using first the maps without PSs contamination and finally the ones with PSs in order to be able to freely apply this approach on real maps without being conditioned by a non-optimal removal of PS. In the second case, the best linear correlation with $\log_{10}(\chi_{500})$ is $\sim 68\%$.
 
\item All the clusters in CHEX-MATE sample are classified by the dynamical state with the inferred relaxation parameter.

\item The dynamical state of the full population appears homogeneously distributed between relaxed and disturbed objects and there is no clear evidence for mass or redshift dependencies.

\item This new classification is consistent with the previous one of \cite{Campitiello:2022} where they used 4 classical indicators and a combination of them. By definition, ZPs study the morphology of the full map considered by bringing together all the main features in a single indicator.

\item 21 clusters are in common with the dataset investigated by \cite{Capalbo:2025} where ZPs were applied on tSZ maps of only nearby \planck clusters, $z<0.1$. 
We find a mild correlation, $r_{Pearson}=0.50 \pm 0.16$, between the two dynamical state estimates, both based on the morphology of the ICM distribution but obtained with two different instruments and spectral bands. However, this comparison seems to be partially affected by the different robustness of the two calibrations of $\mathcal{C}$ - $\log_{10}(\chi_{500})$, mainly due to the angular resolutions and noise.
\end{enumerate}

The natural extension of this work is to compare the classification obtained with the ZPs on the CHEX-MATE clusters with those in common with the NIKA2 LPSZ sample \citep{Pappalardo:2025}.
As expected, the high angular resolution of NIKA2 camera, more close to \XMM resolution, increases the reliability of the dynamical state inference with ZPs in tSZ images.

As a further application we will extend the use of ZPs to classify the dynamical state of large surveys, such as the clusters observed with eROSITA and compare it with the recent analyses of \cite{Ghiradini:2022} and \cite{Zenteno:2025}.

\vspace{0.3cm}

\begin{acknowledgements}
The authors thank the anonymous referee for their comments and suggestions, which helped improve the quality of this paper.
 This work has been made possible by \textsc{The Three Hundred} collaboration. The simulations used in this paper have been performed in the MareNostrum Supercomputer at the Barcelona Supercomputing Center, thanks to CPU time granted by the Red Española de Supercomputaci\'on. As part of \textsc{The Three Hundred} project, this work has received financial support from the European Union’s Horizon 2020 Research and Innovation programme under the Marie Skłodowska-Curie grant agreement number 734374, the LACEGAL project. 
 A.F. acknowledges the use of the ADHOC (Astrophysical Data HPC Operating Center) resources, within the project "Strengthening the Italian Leadership in ELT and SKA (STILES)", proposal nr. IR0000034, admitted and eligible for funding from the funds referred to in the D.D. prot. no. 245 of August 10, 2022 and D.D. 326 of August 30, 2022, funded under the program "Next Generation EU" of the European Union, “Piano Nazionale di Ripresa e Resilienza” (PNRR) of the Italian Ministry of University and Research (MUR), “Fund for the creation of an integrated system of research and innovation infrastructures”, Action 3.1.1 "Creation of new IR or strengthening of existing IR involved in the Horizon Europe Scientific Excellence objectives and the establishment of networks".
 A.F., M.D.P., E.P., R.W and A.B. acknowledge financial support from PRIN-MUR grant 20228B938N {\it"Mass and selection biases of galaxy clusters: a multi-probe approach"} funded by the European Union Next generation EU, Mission 4 Component 2 CUP B53D23004790006. This research was also supported by the International Space Science Institute (ISSI) in Bern, through ISSI International Team project \#565 ({\it Multi-Wavelength Studies of the Culmination of Structure Formation in the Universe}).
 G.Y. thanks the Ministerio de Ciencia e Innovaci\'on (Spain) for financial support under Project grant PID2021-122603NB-C21. 
 B.J.M. acknowledges support from STFC grant ST/V000454/1. 
 S.E., M.S., M.R., H.B., F.D.L. and P.M. acknowledge the financial contribution from the contracts Prin-MUR 2022 supported by Next Generation EU (M4.C2.1.1, n.20227RNLY3 {\it The concordance cosmological model: stress-tests with galaxy clusters}). 
 S.E., M, R… acknowledges the financial contribution from the European Union’s Horizon 2020 Programme under the AHEAD2020 project (grant agreement n. 871158). 
 M.S. acknowledges financial contributions from contract INAF mainstream project 1.05.01.86.10, INAF Theory Grant 2023: Gravitational lensing detection of matter distribution at galaxy cluster boundaries and beyond (1.05.23.06.17), INAF Guest Observer Grant 2024: Towards anchoring the mass scale of galaxy clusters with galaxy kinematics (1.05.24.02.15), and contract Prin-MUR 2022 supported by Next Generation EU (n.20227RNLY3, The concordance cosmological model: stress-tests with galaxy clusters).
 H.B., F.D.L., and P.M. acknowledge support by the Fondazione ICSC , Spoke 3 Astrophysics and Cosmos Observations. National Recovery and Resilience Plan (Piano Nazionale di Ripresa e Resilienza, PNRR)  Project ID CN\_00000013 "Italian Research Center on  High-Performance Computing, Big Data and Quantum Computing"  funded by MUR Missione 4 Componente 2 Investimento 1.4: Potenziamento strutture di ricerca e creazione di "campioni nazionali di R\&S (M4C2-19)" - Next Generation EU (NGEU).
 J.S. was supported by NASA Astrophysics Data Analysis Program (ADAP) Grant 80NSSC21K1571. 
 A.B. acknowledges the financial contribution from the Horizon Europe grant ERC-CoG BELOVED, n. 101169773. 
 L.L. acknowledges the financial contribution from the INAF grant 1.05.12.04.01. 
 E.P. acknowledges support from CNES, the French national space agency, and from ANR the French Agence Nationale de la Recherche, under grant ANR-22-CE31-0010.
 G.W.P. acknowledges long-term support from CNES, the French space agency.
 M.G. acknowledges support from the ERC Consolidator Grant \textit{BlackHoleWeather} (101086804).
 
 This research made use of POPPY, an open-source optical propagation Python package originally
developed for the JamesWebb Space Telescope project (\citeay{Perrin:2012}).
\end{acknowledgements}

\raggedbottom
\bibliographystyle{aa}
\bibliography{export-bibtex}

\begin{appendix}
\section{Calibration of $\mathcal{C}$ with $\log_{10}(\chi_{500})$ without point sources}\label{AppA}

\begin{figure}[h]
\centering
\includegraphics[width=0.48\textwidth]{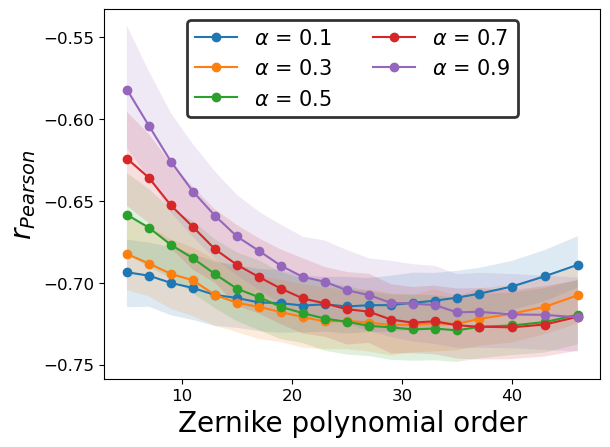}
\caption{Linear correlation values between $\mathcal{C}$ and $\log_{10}(\chi_{500})$ at different $\alpha$, as in the legend, and $n$ values in the x-axis. The points are the median values of correlation distributions while the shaded regions enclose the 16th and 84th percentiles.}
\label{fig:r_vs_alpha}
\end{figure}

The first calibration step is performed on mock X-ray images without PS contamination, representing the ideal best-case scenario in which the sources are completely absent.  
The calibration aims at determining the best-performing parameters $\alpha$ and $n$ for the indicator $\mathcal{C}$, which maximize the correlation with the dynamical state, quantified with the relaxation parameter, $\chi_{500}$. 

The Pearson correlation between $\mathcal{C}$ and $\log_{10}(\chi_{500})$ is estimated by varying the ZP order from 5 to 46 and the power from 0.1 to 0.9, as shown in Fig.~\ref{fig:r_vs_alpha}. The different values of $\alpha$ are listed in the legend with color code. The median correlation values are plotted with dots with shaded regions corresponding to the 16th-84th percentiles. The best value of $r_{Pearson}$ is equal to $-0.73\pm0.02$ with $p\text{-value}\sim 10^{-15}$. There is not a clear minimum within the correlation uncertainties but, to be conservative, we select $n=29$ and $\alpha=0.3$.

\begin{figure}
\centering
\includegraphics[width=0.47\textwidth]{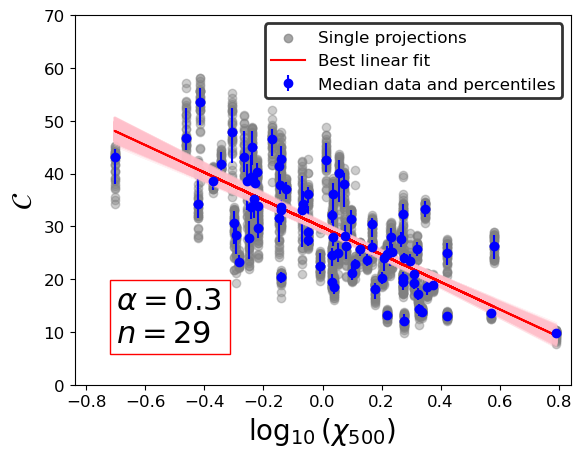}
\caption{$\mathcal{C}$ vs $\log_{10}(\chi_{500})$ relation in the case of \thethree image dataset. The best linear fit, as solid red line, is computed with the median values of slope and offset derived from their bootstrap distributions with $\alpha=0.3$ and $n = 29$. The gray points refer to 40 projections of each cluster while the blue points are the median values with 16th and 84th percentiles. The best fit obtained for each bootstrap run is reported as a pink solid line.}
\label{fig:CvsChi1}
\end{figure}

Figure~\ref{fig:CvsChi1} shows the calibrated relation between $\mathcal{C}$, computed with these values, and $\log_{10}(\chi_{500})$.
For each cluster, the 40 projections are plotted, with the median values and their associated uncertainties.
The best linear fit, derived from the bootstrap distributions, is shown as a solid red line, with the fits from individual bootstrap iterations being displayed as solid pink lines.
The final equation, including median parameters and 16th–84th percentile confidence intervals, is the following:
\begin{equation}\label{CvsChi_noPS}
    \mathcal{C}(n=29,\alpha=0.3) = 29.83^{+0.29}_{-0.31} + (-25.91^{+1.10}_{-1.05})\cdot \log_{10}(\chi_{500})
\end{equation}

\section{Uncertainties on $\mathcal{C}$ due to projection effects}\label{AppB}
Projection effects related to observations from different LOS. generate uncertainty in the estimate of the parameter $\mathcal{C}$, which consequently affects the dynamical state indicator $\chi_{500}$. 

\begin{figure}
\centering
\includegraphics[width=0.49\textwidth]{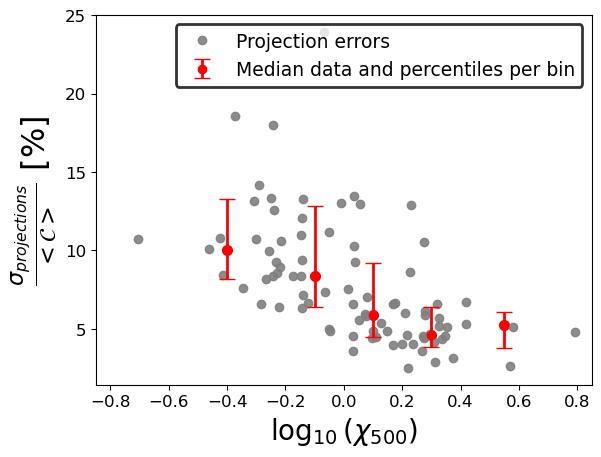}
\caption{Relative uncertainty due to projection effects as a function of $\log_{10}(\chi_{500})$. The gray points are the relative errors derived from the distribution of 40 independent LOS. for each cluster.
The red data show the median values of these uncertainties with the 16th and 84th percentiles computed in each bin of $\log_{10}(\chi_{500})$.}
\label{fig:relative_error}
\end{figure}

The relative errors, $i.e.$ the differences of 84th and 16th percentiles divided by the median value of $\mathcal{C}$ estimated from the projection distributions of each cluster (see Section~\ref{sec:Mock}), are shown as gray points in Fig.~\ref{fig:relative_error}. 
It can be observed how the uncertainty is dependent on the relaxation status of clusters. The median values of the relative errors per bin of $\log_{10}(\chi_{500})$ increase when the relaxation indicator decreases, namely when we are considering more and more perturbed structures.

\section{Dependence of $C$ on the different sampling within $R_{500}$}\label{AppC}

The numerical computation of the Zernike coefficients $c_{nm}$ (Eq.~\ref{c_nm}) relies on a discrete integration of the photon count map over a circular aperture with an angular radius equal to $\theta_{500}=R_{500}/d_{A}(z)$, where $d_{A}(z)$ is the angular diameter distance. Therefore, it is necessary to verify that the resulting indicator $C$ is stable with respect to the sampling, quantified by the number of independent resolution elements enclosed within the aperture, 
\begin{equation}
\mathrm{Sampling} = \left(2\theta_{500}/\theta_{\mathrm{FWHM}}\right)^2 
\end{equation}

\begin{figure}
    \centering
    \includegraphics[width=0.48\textwidth]{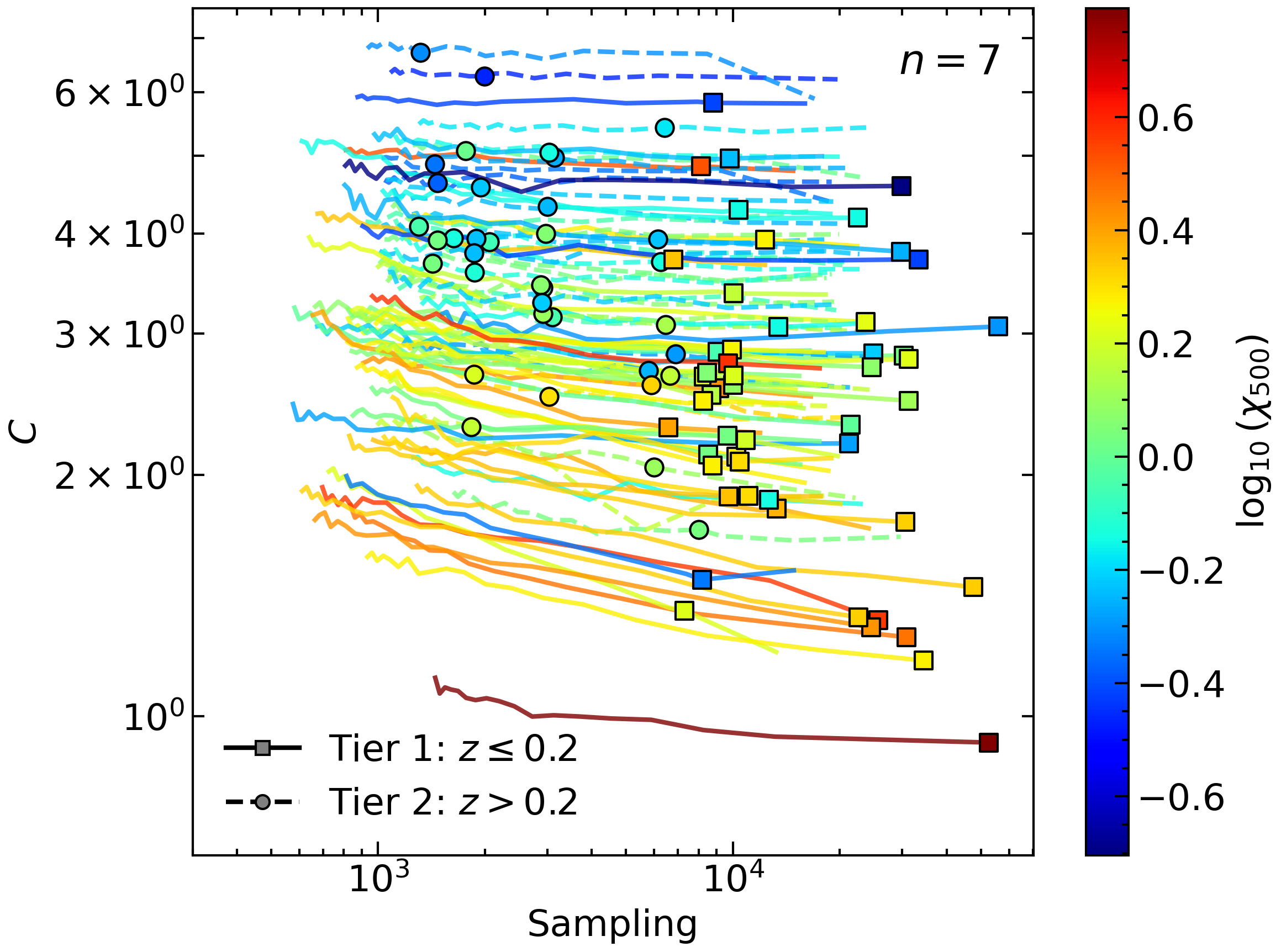}
    \caption{$C$ as a function of the sampling within $R_{500}$. 
    Each curve is colour-coded according to $\log_{10}(\chi_{500})$, as indicated by the colour bar on the right. Solid lines and square markers correspond to Tier-1 clusters, while dashed lines and circular markers identify Tier-2 objects.}
    \label{fig:sampling_n7}
\end{figure}

\begin{figure}
    \centering
    \includegraphics[width=0.48\textwidth]{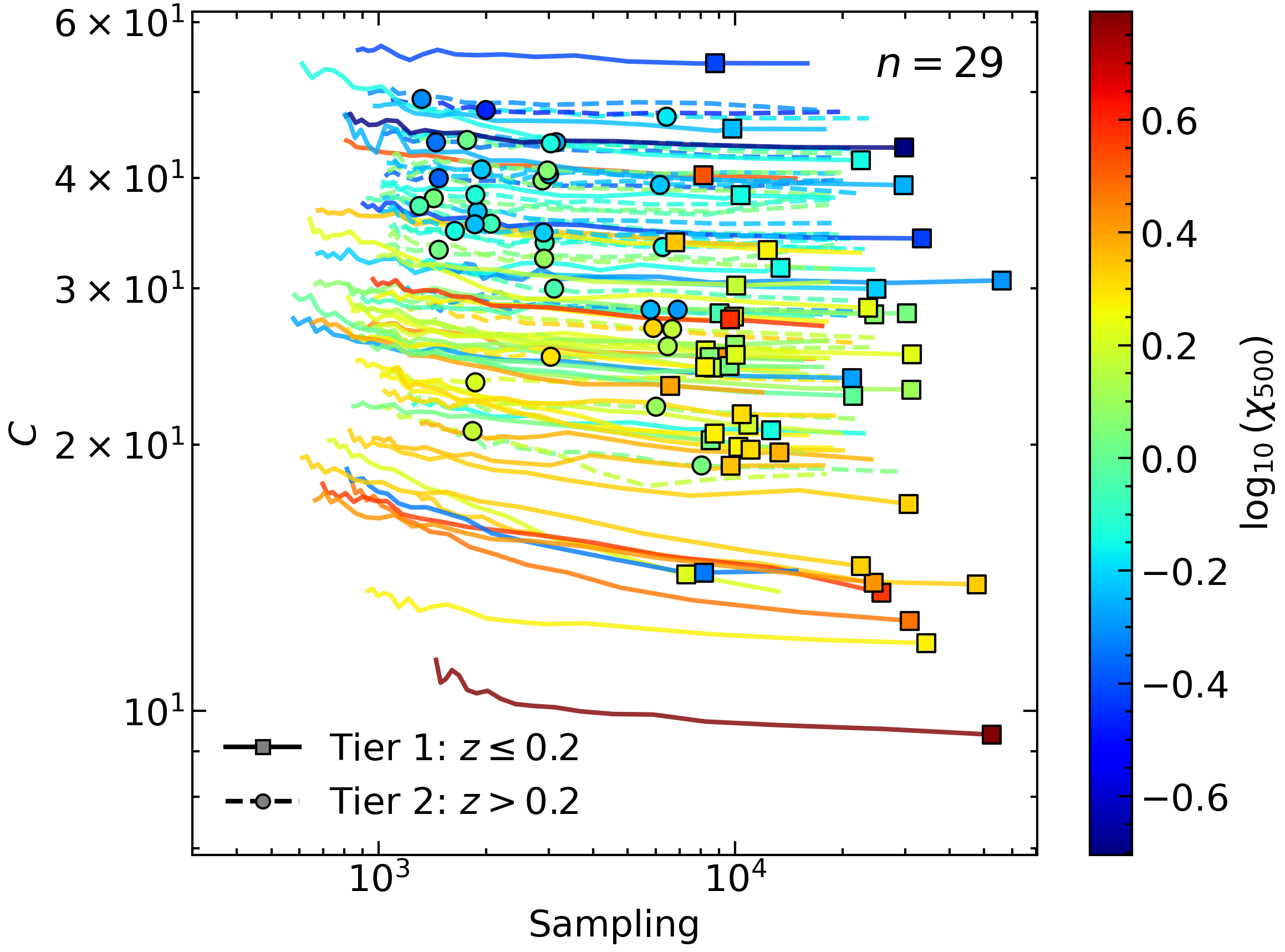}
    \caption{$C$ as a function of the sampling within $R_{500}$. The colour of each curve encodes the value of $\log_{10}(\chi_{500})$, following the colour bar on the right. Tier-1 clusters are shown with solid lines and square markers, whereas Tier-2 clusters are represented with dashed lines and circular markers.}
    \label{fig:sampling_n29}
\end{figure}

In Figs.\ref{fig:sampling_n7} and\ref{fig:sampling_n29} we show $C$, computed with $\alpha = 0.3$ and polynomial orders $n = 7$ and $n = 29$, respectively, as a function of the sampling. For each cluster, the map was rescaled to ten different physical scales (kpc pixel$^{-1}$), covering the full range explored by the sample. The marker along each curve identifies the original map. Each curve is colour-coded according to the corresponding value of $\log_{10}(\chi_{500})$, from blue (disturbed) to red (relaxed). Solid lines and square markers refer to Tier-1 clusters, while dashed lines and circular markers identify Tier-2 objects.

Both Figures show that $C$ reaches a stable asymptotic value 
already at sampling of $\sim 5 \times 10^{3}$, remaining constant for larger values. The convergence behavior is consistent across both polynomial orders and across the full dynamical state range spanned by the sample, confirming the stability of the indicator against the sampling of $R_{500}$. The relative order of the clusters in $C$ and hence their dynamical state ranking is preserved at all sampling values explored, indicating that the discretisation of the aperture does not introduce any systematic effects. The spread among curves at fixed sampling  reflects the morphological diversity of the sample. 

\section{Dependence of the $\mathcal{C}$–$\log_{10}(\chi_{500})$ calibration on $R_{500}$ values} \label{AppD}
To assess the robustness of the $\mathcal{C}$–$\log_{10}(\chi_{500})$ calibration against the possible uncertainties in $R_{500}$, we repeated the analysis on the CHEX-MATE maps, as described in Sec.~\ref{CHEX_app}, perturbing the fiducial $R_{500}$ value by $\pm5\%$.

\begin{figure}
\centering
\includegraphics[width=0.47\textwidth]{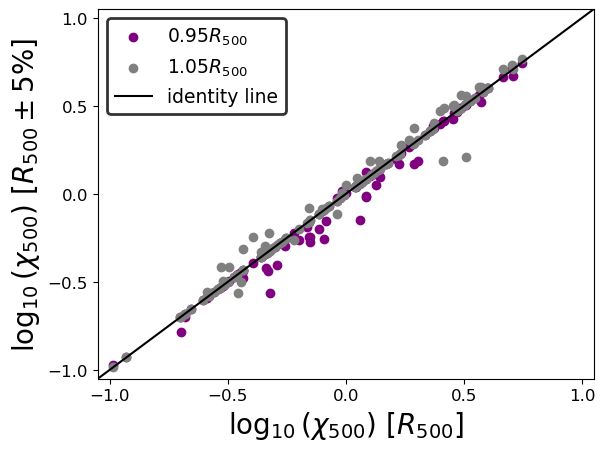}
\caption{Robustness of the $\mathcal{C}$–$\log_{10}(\chi_{500})$ calibration $vs$ precision of $R_{500}$ values. The plot compares the indicators $\log_{10}(\chi_{R_{500} \pm 5\%})$, computed by perturbing the $R_{500}$ value by $\pm5\%$, with the reference values $\log_{10}(\chi_{R_{500}})$ obtained using the nominal $R_{500}$. Purple and gray points represent the dynamical state indicators derived within $0.95 \cdot R_{500}$ and $1.05 \cdot R_{500}$, respectively. The black solid line indicates the identity relation.}
\label{fig:robustness}
\end{figure}

The results are presented in Fig.~\ref{fig:robustness}. The scatter plot comparing the recalculated indicators $\log_{10}(\chi_{R_{500} \pm 5\%})$ with the original $\log_{10}(\chi_{R_{500}})$ shows minimal deviation from the identity line, indicating that the $\mathcal{C}$–$\log_{10}(\chi_{500})$ relation is highly robust. The degree of dispersion is quantified as:
\begin{equation}
    \Delta = |\log_{10}(\chi_{R_{500}\pm 5\%}) - \log_{10}(\chi_{R_{500}})|.
\end{equation}
Low values of $\Delta$ indicate minimal deviation from the identity line, confirming the robustness of the $\mathcal{C}$–$\log_{10}(\chi_{500})$ relation. We find a median value of $\Delta \sim 0.00$ when $\mathcal{C}$ is computed within either $0.95 \cdot R_{500}$ or $1.05 \cdot R_{500}$, with corresponding IQRs of $0.02$ and $0.03$, respectively.

The calibration remains robust even under larger perturbations. Repeating the same analysis with a $\pm10\%$ variation in $R_{500}$, we obtain median dispersions of $\Delta_{1.10 R_{500}} = 0.02$ and $\Delta_{0.90 R_{500}} = 0.03$, and IQRs of $0.05$ and $0.09$, respectively. All numerical values from this robustness test are summarized in Table~\ref{tab:robustness}. 

\begin{table}
\caption{Robustness of the relaxation parameter against variations in $R_{500}$}
\centering
\setlength{\tabcolsep}{5pt}
\renewcommand{\arraystretch}{1.2} 
\begin{tabular}{lcccc}
\hline
& $R_{500}+5\%$ & $R_{500}-5\%$ & $R_{500}+10\%$ & $R_{500}-10\%$ \\
\hline
$\Delta_{\text{median}}$ & 0.00 & 0.00 & 0.02 & 0.03 \\
$IQR_\Delta$ & 0.03 & 0.02 & 0.05 & 0.09 \\
\hline
\end{tabular}
\tablefoot{Median values and interquartile ranges of $\Delta$, computed within circular apertures perturbing by $\pm5\%$ and $\pm10\%$ the nominal $R_{500}$ value.}
\label{tab:robustness}
\end{table}

\section{Comparison with classical indicators}
\label{AppE}
\begin{figure}
\centering
\includegraphics[width=0.47\textwidth]{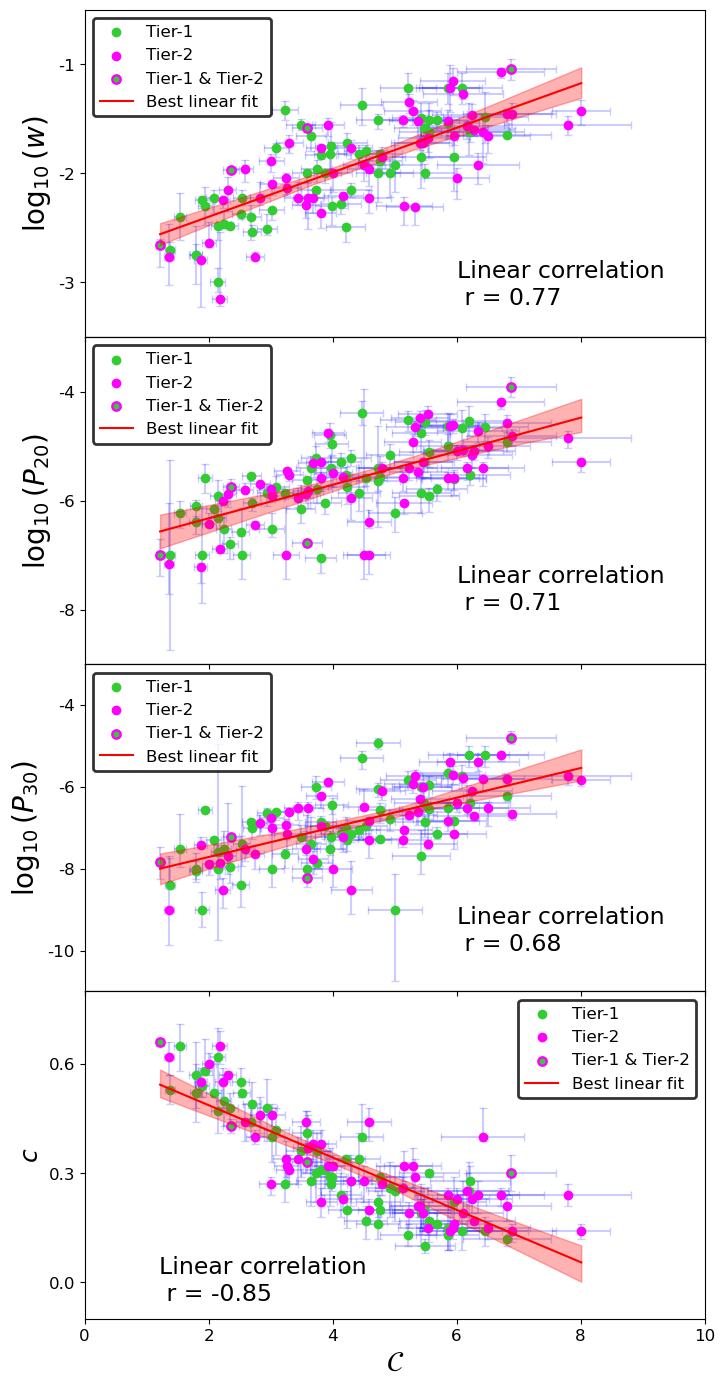}
\caption{Comparison between classical morphological indicators, estimated in \cite{Campitiello:2022}, and $\mathcal{C}$. Centroid shift $w$, second order power ratio $P_{20}$, third order power ratio $P_{30}$ and light concentration $c$ are plotted in this order, going from top to bottom panel. In each plot the best fit is shown as a solid red line and the uncertainty ranges reported as light red colored regions.}
\label{fig:indicators}
\end{figure}

The correlation of the ZP indicator $\mathcal{C}$ with the 4 classical morphological parameters investigated in \cite{Campitiello:2022} is shown in Fig.~\ref{fig:indicators}.
The best agreement is between $\mathcal{C}$ and the concentration ratio with an anticorrelation equal to $r_{Pearson}=-0.85$ with $p\text{-value} \sim 10^{-33}$. Instead, the logarithm with base 10 of the centroid shift is $r_{Pearson}=0.77$ with $p\text{-value} \sim 10^{-24}$, and of the power ratios $P_{20}$ and $P_{30}$ is $r_{Pearson}=0.77$ with $p\text{-value} \sim 10^{-19}$ and $r_{Pearson}=0.71$ with $p\text{-value} \sim 10^{-17}$, respectively.

The best linear fit, reported as solid red lines with the uncertainty ranges shown as red colored regions, are also reported in the following list for each classical morphological indicator:

\setlength{\jot}{7pt}
\begin{gather}
 \log_{10}(w) = -2.81^{+0.15}_{-0.14} + 0.20^{+0.03}_{-0.04}\cdot \mathcal{C} \\
 \log_{10}(P_{20}) = -6.95^{+0.43}_{-0.39} + 0.31^{+0.08}_{-0.08}\cdot \mathcal{C} \\
 \log_{10}(P_{30}) = -8.44^{+0.41}_{-0.57} + 0.36^{+0.11}_{-0.08}\cdot \mathcal{C} \\
 c = 0.63^{+0.06}_{-0.05} - 0.07^{+0.01}_{-0.01}\cdot \mathcal{C}.
\end{gather}

\section{Morphology and dynamical state Tables}\label{AppTab}

The combined morphological parameter $M$ computed by \protect\cite{Campitiello:2022} and ZP indicators, estimated in this work, of 116 clusters in CHEX-MATE dataset are listed in Table~\ref{final_table}.

In Table~\ref{final_table2} we list the dynamical state, inferred through ZPs, of 21 common clusters observed in X-
ray by CHEX-MATE, this work, and at microwave band by Planck, computed in \cite{Capalbo:2025}. 

\onecolumn
\begin{table}[p]
\caption{Morphological indicators and relaxation parameters of the CHEX-MATE clusters}
\centering
\label{final_table}

\scriptsize
\renewcommand{\arraystretch}{1.7}
\setlength{\tabcolsep}{3pt}

\begin{minipage}[t]{0.325\textwidth}
\vspace{0pt}
\centering
\begin{tabular}{|
L{2.25cm}
@{\hspace{3pt}}
C{0.85cm}
@{\hspace{5pt}}
C{1.25cm}
@{\hspace{4pt}}
R{0.55cm}
|}
\hline
\makebox[2.25cm][c]{\textbf{\small Cluster name}} &
\makebox[0.85cm][c]{\small $\mathcal{C}$} &
\makebox[1.25cm][c]{\small $\log_{10}(\chi_{500})$} &
\makebox[0.55cm][c]{\small $M$} \\
\hline

PSZ2G000.13+78.04  & $5.43^{+0.47}_{-0.47}$ & $-0.33^{+0.12}_{-0.11}$ &  0.59\\
PSZ2G004.45-19.55  & $3.61^{+0.24}_{-0.24}$ & $0.14^{+0.06}_{-0.06} $ & -0.28\\
PSZ2G006.49+50.56  & $1.38^{+0.08}_{-0.08}$ & $0.71^{+0.03}_{-0.03} $ & -1.65\\
PSZ2G008.31-64.74  & $5.41^{+0.47}_{-0.47}$ & $-0.32^{+0.12}_{-0.11}$ &  0.82\\
PSZ2G008.94-81.22  & $6.10^{+0.64}_{-0.64}$ & $-0.50^{+0.16}_{-0.16}$ &  1.06\\
PSZ2G021.10+33.24  & $1.22^{+0.07}_{-0.07}$ & $0.74^{+0.03}_{-0.03} $ & -1.59\\
PSZ2G028.89+60.13  & $1.80^{+0.10}_{-0.10}$ & $0.60^{+0.03}_{-0.03} $ & -1.25\\
PSZ2G031.93+78.71  & $3.81^{+0.25}_{-0.25}$ & $0.09^{+0.06}_{-0.06} $ & -0.47\\
PSZ2G033.81+77.18  & $1.90^{+0.11}_{-0.11}$ & $0.57^{+0.03}_{-0.03} $ & -1.58\\
PSZ2G040.03+74.95  & $4.21^{+0.32}_{-0.32}$ & $-0.02^{+0.08}_{-0.08}$ & -0.41\\
PSZ2G040.58+77.12  & $5.55^{+0.48}_{-0.48}$ & $-0.36^{+0.12}_{-0.12}$ &  0.56\\
PSZ2G041.45+29.10  & $5.68^{+0.49}_{-0.49}$ & $-0.39^{+0.12}_{-0.12}$ &  0.40\\
PSZ2G042.81+56.61  & $4.76^{+0.36}_{-0.36}$ & $-0.16^{+0.09}_{-0.09}$ & -0.05\\
PSZ2G044.20+48.66  & $2.36^{+0.13}_{-0.13}$ & $0.46^{+0.03}_{-0.04} $ & -0.39\\
PSZ2G044.77-51.30  & $3.45^{+0.23}_{-0.23}$ & $0.18^{+0.06}_{-0.05} $ & -0.28\\
PSZ2G046.10+27.18  & $6.51^{+0.68}_{-0.68}$ & $-0.60^{+0.17}_{-0.17}$ &  0.80\\
PSZ2G046.88+56.48  & $6.46^{+0.68}_{-0.68}$ & $-0.59^{+0.17}_{-0.17}$ &  1.41\\
PSZ2G048.10+57.16  & $6.81^{+0.71}_{-0.71}$ & $-0.68^{+0.18}_{-0.18}$ &  1.03\\
PSZ2G049.22+30.87  & $2.15^{+0.12}_{-0.12}$ & $0.51^{+0.03}_{-0.03} $ & -1.43\\
PSZ2G049.32+44.37  & $3.65^{+0.24}_{-0.24}$ & $0.13^{+0.06}_{-0.06} $ &  0.08\\
PSZ2G050.40+31.17  & $3.74^{+0.25}_{-0.25}$ & $0.10^{+0.06}_{-0.06} $ & -0.48\\
PSZ2G053.53+59.52  & $4.73^{+0.36}_{-0.36}$ & $-0.15^{+0.09}_{-0.09}$ &  0.98\\
PSZ2G055.59+31.85  & $2.83^{+0.16}_{-0.16}$ & $0.34^{+0.04}_{-0.04} $ & -0.46\\
PSZ2G056.77+36.32  & $2.70^{+0.15}_{-0.15}$ & $0.37^{+0.04}_{-0.04} $ & -0.81\\
PSZ2G056.93-55.08  & $6.28^{+0.66}_{-0.66}$ & $-0.54^{+0.16}_{-0.16}$ &  0.67\\
PSZ2G057.25-45.34  & $3.03^{+0.20}_{-0.20}$ & $0.28^{+0.05}_{-0.05} $ & -0.49\\
PSZ2G057.61+34.93  & $4.73^{+0.36}_{-0.36}$ & $-0.15^{+0.09}_{-0.09}$ &  0.49\\
PSZ2G057.78+52.32  & $6.20^{+0.65}_{-0.65}$ & $-0.52^{+0.16}_{-0.16}$ &  1.08\\
PSZ2G057.92+27.64  & $1.94^{+0.11}_{-0.11}$ & $0.56^{+0.03}_{-0.03} $ & -0.49\\
PSZ2G062.46-21.35  & $2.53^{+0.14}_{-0.14}$ & $0.41^{+0.04}_{-0.04} $ & -1.10\\
PSZ2G066.41+27.03  & $5.53^{+0.48}_{-0.48}$ & $-0.35^{+0.12}_{-0.12}$ &  0.74\\
PSZ2G066.68+68.44  & $2.15^{+0.12}_{-0.12}$ & $0.51^{+0.03}_{-0.03} $ & -1.02\\
PSZ2G067.17+67.46  & $2.35^{+0.13}_{-0.13}$ & $0.46^{+0.03}_{-0.04} $ & -1.29\\
PSZ2G067.52+34.75  & $2.08^{+0.12}_{-0.12}$ & $0.53^{+0.03}_{-0.03} $ & -0.79\\
PSZ2G068.22+15.18  & $4.24^{+0.32}_{-0.32}$ & $-0.02^{+0.08}_{-0.08}$ &  0.14\\
PSZ2G071.63+29.78  & $5.85^{+0.51}_{-0.51}$ & $-0.43^{+0.13}_{-0.12}$ &  0.94\\
PSZ2G072.62+41.46  & $5.16^{+0.45}_{-0.45}$ & $-0.26^{+0.11}_{-0.11}$ & -0.46\\
PSZ2G073.97-27.82  & $2.58^{+0.14}_{-0.14}$ & $0.40^{+0.04}_{-0.04} $ & -0.50\\
PSZ2G075.71+13.51  & $3.59^{+0.24}_{-0.24}$ & $0.14^{+0.06}_{-0.06} $ & -0.66\\

\hline
\end{tabular}
\end{minipage}
\hfill
\begin{minipage}[t]{0.325\textwidth}
\vspace{0pt}
\centering
\begin{tabular}{|
L{2.25cm}
@{\hspace{3pt}}
C{0.85cm}
@{\hspace{5pt}}
C{1.25cm}
@{\hspace{4pt}}
R{0.55cm}
|}
\hline
\makebox[2.25cm][c]{\textbf{\small Cluster name}} &
\makebox[0.85cm][c]{\small $\mathcal{C}$} &
\makebox[1.25cm][c]{\small $\log_{10}(\chi_{500})$} &
\makebox[0.55cm][c]{\small $M$} \\
\hline

PSZ2G077.90-26.63 & $3.02^{+0.20}_{-0.20}$ & $0.29^{+0.05}_{-0.05} $ & -1.03\\
PSZ2G080.16+57.65 & $5.86^{+0.51}_{-0.51}$ & $-0.44^{+0.13}_{-0.12}$ &  1.40\\
PSZ2G080.37+14.64 & $5.01^{+0.44}_{-0.44}$ & $-0.22^{+0.11}_{-0.11}$ & -0.72\\
PSZ2G080.41-33.24 & $3.48^{+0.23}_{-0.23}$ & $0.17^{+0.06}_{-0.05} $ & -0.20\\
PSZ2G083.29-31.03 & $4.79^{+0.37}_{-0.37}$ & $-0.16^{+0.09}_{-0.09}$ &  0.36\\
PSZ2G083.86+85.09 & $3.88^{+0.25}_{-0.25}$ & $0.07^{+0.06}_{-0.06} $ & -0.26\\
PSZ2G085.98+26.69 & $5.55^{+0.48}_{-0.48}$ & $-0.36^{+0.12}_{-0.12}$ &  0.50\\
PSZ2G087.03-57.37 & $5.13^{+0.45}_{-0.45}$ & $-0.25^{+0.11}_{-0.11}$ &  0.17\\
PSZ2G092.71+73.46 & $5.32^{+0.46}_{-0.46}$ & $-0.30^{+0.11}_{-0.11}$ &  0.42\\
PSZ2G094.69+26.36 & $5.96^{+0.52}_{-0.52}$ & $-0.46^{+0.13}_{-0.13}$ &  0.20\\
PSZ2G098.44+56.59 & $5.47^{+0.48}_{-0.48}$ & $-0.34^{+0.12}_{-0.12}$ &  0.62\\
PSZ2G099.48+55.60 & $6.09^{+0.64}_{-0.64}$ & $-0.50^{+0.16}_{-0.15}$ &  1.41\\
PSZ2G105.55+77.21 & $3.98^{+0.26}_{-0.26}$ & $0.04^{+0.06}_{-0.06} $ &  0.10\\
PSZ2G106.87-83.23 & $3.25^{+0.21}_{-0.21}$ & $0.23^{+0.06}_{-0.05} $ & -0.65\\
PSZ2G107.10+65.32 & $5.24^{+0.45}_{-0.45}$ & $-0.28^{+0.11}_{-0.11}$ &  0.66\\
PSZ2G111.61-45.71 & $4.17^{+0.32}_{-0.32}$ & $-0.01^{+0.08}_{-0.08}$ & -0.12\\
PSZ2G111.75+70.37 & $5.21^{+0.45}_{-0.45}$ & $-0.27^{+0.11}_{-0.11}$ &  1.47\\
PSZ2G113.29-29.69 & $4.29^{+0.33}_{-0.33}$ & $-0.04^{+0.08}_{-0.08}$ & -0.06\\
PSZ2G113.91-37.01 & $6.25^{+0.65}_{-0.65}$ & $-0.54^{+0.16}_{-0.16}$ &  0.74\\
PSZ2G114.79-33.71 & $4.14^{+0.32}_{-0.32}$ & $0.01^{+0.08}_{-0.07} $ & -0.07\\
PSZ2G124.20-36.48 & $6.88^{+0.72}_{-0.72}$ & $-0.70^{+0.18}_{-0.18}$ &  1.60\\
PSZ2G143.26+65.24 & $7.79^{+1.03}_{-1.03}$& $-0.93^{+0.26}_{-0.25} $ &  0.87\\
PSZ2G149.39-36.84 & $4.76^{+0.36}_{-0.36}$ & $-0.16^{+0.09}_{-0.09}$ &  0.37\\
PSZ2G155.27-68.42 & $6.17^{+0.65}_{-0.65}$ & $-0.52^{+0.16}_{-0.16}$ &  0.44\\
PSZ2G159.91-73.50 & $3.30^{+0.22}_{-0.22}$ & $0.21^{+0.06}_{-0.05} $ &  0.17\\
PSZ2G172.74+65.30 & $3.96^{+0.26}_{-0.26}$ & $0.05^{+0.06}_{-0.06} $ &  0.14\\
PSZ2G172.98-53.55 & $6.00^{+0.52}_{-0.52}$ & $-0.47^{+0.13}_{-0.13}$ &  0.36\\
PSZ2G179.09+60.12 & $1.54^{+0.09}_{-0.09}$ & $0.66^{+0.03}_{-0.03} $ & -1.09\\
PSZ2G186.37+37.26 & $3.27^{+0.21}_{-0.21}$ & $0.22^{+0.06}_{-0.05} $ & -0.20\\
PSZ2G187.53+21.92 & $2.94^{+0.16}_{-0.16}$ & $0.31^{+0.04}_{-0.04} $ & -0.62\\
PSZ2G192.18+56.12 & $4.92^{+0.38}_{-0.38}$ & $-0.20^{+0.09}_{-0.09}$ &  0.19\\
PSZ2G195.75-24.32 & $4.58^{+0.35}_{-0.35}$ & $-0.11^{+0.09}_{-0.08}$ & -0.28\\
PSZ2G201.50-27.31 & $4.00^{+0.31}_{-0.31}$ & $0.04^{+0.08}_{-0.07} $ & -0.37\\
PSZ2G204.10+16.51 & $4.42^{+0.34}_{-0.34}$ & $-0.07^{+0.08}_{-0.08}$ & -0.17\\
PSZ2G205.93-39.46 & $3.68^{+0.24}_{-0.24}$ & $0.12^{+0.06}_{-0.06} $ & -0.47\\
PSZ2G206.45+13.89 & $3.92^{+0.26}_{-0.26}$ & $0.06^{+0.06}_{-0.06} $ &  0.70\\
PSZ2G207.88+81.31 & $6.34^{+0.66}_{-0.66}$ & $-0.56^{+0.17}_{-0.16}$ &  0.81\\
PSZ2G208.80-30.67 & $5.93^{+0.52}_{-0.52}$ & $-0.45^{+0.13}_{-0.13}$ &  1.43\\
PSZ2G210.64+17.09 & $5.45^{+0.47}_{-0.47}$ & $-0.33^{+0.12}_{-0.11}$ &  0.68\\

\hline
\end{tabular}
\end{minipage}
\hfill
\begin{minipage}[t]{0.325\textwidth}
\vspace{0pt}
\centering
\begin{tabular}{|
L{2.25cm}
@{\hspace{3pt}}
C{0.85cm}
@{\hspace{5pt}}
C{1.25cm}
@{\hspace{4pt}}
R{0.55cm}
|}
\hline
\makebox[2.25cm][c]{\textbf{\small Cluster name}} &
\makebox[0.85cm][c]{\small $\mathcal{C}$} &
\makebox[1.25cm][c]{\small $\log_{10}(\chi_{500})$} &
\makebox[0.55cm][c]{\small $M$} \\
\hline

PSZ2G216.62+47.00 & $6.42^{+0.67}_{-0.67}$ & $-0.58^{+0.17}_{-0.17}$ &  0.35\\
PSZ2G217.09+40.15 & $3.09^{+0.20}_{-0.20}$ & $0.27^{+0.05}_{-0.05} $ & -0.10\\
PSZ2G217.40+10.88 & $1.79^{+0.10}_{-0.10}$ & $0.60^{+0.03}_{-0.03} $ & -1.41\\
PSZ2G218.59+71.31 & $5.49^{+0.48}_{-0.48}$ & $-0.34^{+0.12}_{-0.12}$ &  0.89\\
PSZ2G218.81+35.51 & $4.47^{+0.34}_{-0.34}$ & $-0.08^{+0.08}_{-0.08}$ &  0.96\\
PSZ2G224.00+69.33 & $3.98^{+0.26}_{-0.26}$ & $0.04^{+0.06}_{-0.06} $ &  0.13\\
PSZ2G225.93-19.99 & $6.71^{+0.70}_{-0.70}$ & $-0.65^{+0.18}_{-0.17}$ &  1.49\\
PSZ2G226.18+76.79 & $2.69^{+0.15}_{-0.15}$ & $0.37^{+0.04}_{-0.04} $ & -0.47\\
PSZ2G228.16+75.20 & $5.38^{+0.47}_{-0.47}$ & $-0.32^{+0.12}_{-0.11}$ &  0.50\\
PSZ2G229.74+77.96 & $6.81^{+0.71}_{-0.71}$ & $-0.68^{+0.18}_{-0.18}$ &  1.07\\
PSZ2G238.69+63.26 & $6.22^{+0.65}_{-0.65}$ & $-0.53^{+0.16}_{-0.16}$ &  0.34\\
PSZ2G239.27-26.01 & $5.85^{+0.51}_{-0.51}$ & $-0.43^{+0.13}_{-0.12}$ &  0.34\\
PSZ2G241.11-28.68 & $4.50^{+0.34}_{-0.34}$ & $-0.09^{+0.08}_{-0.08}$ & -0.35\\
PSZ2G243.15-73.84 & $5.95^{+0.52}_{-0.52}$ & $-0.46^{+0.13}_{-0.13}$ &  0.39\\
PSZ2G243.64+67.74 & $3.23^{+0.21}_{-0.21}$ & $0.23^{+0.06}_{-0.05} $ &  0.01\\
PSZ2G259.98-63.43 & $4.58^{+0.35}_{-0.35}$ & $-0.11^{+0.09}_{-0.08}$ & -0.78\\
PSZ2G262.27-35.38 & $6.89^{+0.72}_{-0.72}$ & $-0.70^{+0.18}_{-0.18}$ &  0.97\\
PSZ2G262.73-40.92 & $3.81^{+0.25}_{-0.25}$ & $0.09^{+0.06}_{-0.06} $ & -0.41\\
PSZ2G263.68-22.55 & $3.59^{+0.24}_{-0.24}$ & $0.14^{+0.06}_{-0.06} $ & -0.55\\
PSZ2G266.04-21.25 & $3.01^{+0.20}_{-0.20}$ & $0.29^{+0.05}_{-0.05} $ &  0.02\\
PSZ2G266.83+25.08 & $2.23^{+0.12}_{-0.12}$ & $0.49^{+0.03}_{-0.04} $ & -1.12\\
PSZ2G271.18-30.95 & $1.87^{+0.11}_{-0.11}$ & $0.58^{+0.03}_{-0.03} $ & -1.53\\
PSZ2G273.59+63.27 & $5.43^{+0.47}_{-0.47}$ & $-0.33^{+0.12}_{-0.11}$ &  0.32\\
PSZ2G277.76-51.74 & $8.01^{+0.47}_{-0.47}$ & $-0.98^{+0.12}_{-0.13}$ &  1.05\\
PSZ2G278.58+39.16 & $5.29^{+0.46}_{-0.46}$ & $-0.29^{+0.11}_{-0.11}$ &  0.70\\
PSZ2G284.41+52.45 & $2.75^{+0.15}_{-0.15}$ & $0.36^{+0.04}_{-0.04} $ & -1.14\\
PSZ2G285.63+72.75 & $3.73^{+0.24}_{-0.24}$ & $0.11^{+0.06}_{-0.06} $ &  0.22\\
PSZ2G286.98+32.90 & $3.82^{+0.25}_{-0.25}$ & $0.08^{+0.06}_{-0.06} $ &  0.51\\
PSZ2G287.46+81.12 & $4.53^{+0.35}_{-0.35}$ & $-0.10^{+0.09}_{-0.08}$ &  0.34\\
PSZ2G313.33+61.13 & $2.52^{+0.14}_{-0.14}$ & $0.42^{+0.04}_{-0.04} $ & -1.35\\
PSZ2G313.88-17.11 & $2.24^{+0.12}_{-0.12}$ & $0.49^{+0.03}_{-0.04} $ & -1.09\\
PSZ2G324.04+48.79 & $2.00^{+0.11}_{-0.11}$ & $0.55^{+0.03}_{-0.03} $ & -1.35\\
PSZ2G325.70+17.34 & $4.30^{+0.33}_{-0.33}$ & $-0.04^{+0.08}_{-0.08}$ & -0.48\\
PSZ2G339.63-69.34 & $2.18^{+0.12}_{-0.12}$ & $0.50^{+0.03}_{-0.03} $ & -1.82\\
PSZ2G340.36+60.58 & $1.36^{+0.08}_{-0.08}$ &$0.71^{+0.03}_{-0.03}  $ & -1.99\\
PSZ2G340.94+35.07 & $2.30^{+0.13}_{-0.13}$ & $0.47^{+0.03}_{-0.04} $ & -0.82\\
PSZ2G346.61+35.06 & $5.90^{+0.51}_{-0.51}$ & $-0.45^{+0.13}_{-0.13}$ &  1.51\\
PSZ2G349.46-59.95 & $3.57^{+0.23}_{-0.23}$ & $0.15^{+0.06}_{-0.06} $ & -0.71\\

\hline
\end{tabular}
\end{minipage}
\tablefoot{Cluster names are listed in the first column. $\mathcal{C}(n=7,\alpha=0.3)$, $\log_{10}(\chi_{500})$ and the corresponding $M$ computed in \protect\cite{Campitiello:2022}, are reported in the first, second and third columns, respectively}
\end{table}

\onecolumn
\setcounter{table}{1}
\renewcommand{\arraystretch}{1.35}
\begin{longtable}{|l c c|}
\caption{Values of $\log_{10}(\chi_{500})$ derived from the Planck and CHEX-MATE datasets.}

\label{final_table2}\\
\hline
\textbf{Cluster name} &
\textbf{$\log_{10}(\chi_{500})_\mathrm{Planck}$} &
\textbf{$\log_{10}(\chi_{500})_\mathrm{CHEX\mbox{-}MATE}$} \\
\hline
PSZ2G006.49+50.56 & $ 0.61^{+0.04}_{-0.06}$ & $ 0.71^{+0.03}_{-0.03}$ \\
PSZ2G031.93+78.71 & $-0.11^{+0.04}_{-0.05}$ & $ 0.09^{+0.06}_{-0.06}$ \\
PSZ2G033.81+77.18 & $ 0.33^{+0.06}_{-0.04}$ & $ 0.57^{+0.03}_{-0.03}$ \\
PSZ2G040.03+74.95 & $ 0.35^{+0.05}_{-0.05}$ & $-0.02^{+0.08}_{-0.08}$ \\
PSZ2G040.58+77.12 & $-0.10^{+0.05}_{-0.04}$ & $-0.36^{+0.12}_{-0.12}$ \\
PSZ2G042.81+56.61 & $ 1.21^{+0.12}_{-0.10}$ & $-0.16^{+0.09}_{-0.09}$ \\
PSZ2G044.20+48.66 & $-0.09^{+0.04}_{-0.04}$ & $ 0.46^{+0.03}_{-0.04}$ \\
PSZ2G048.10+57.16 & $-0.50^{+0.06}_{-0.05}$ & $-0.68^{+0.18}_{-0.18}$ \\
PSZ2G049.32+44.37 & $-0.55^{+0.06}_{-0.06}$ & $ 0.13^{+0.06}_{-0.06}$ \\
PSZ2G056.77+36.32 & $ 0.95^{+0.10}_{-0.08}$ & $ 0.37^{+0.04}_{-0.04}$ \\
PSZ2G057.61+34.93 & $ 0.78^{+0.09}_{-0.07}$ & $-0.15^{+0.09}_{-0.09}$ \\
PSZ2G057.78+52.32 & $-1.98^{+0.16}_{-0.18}$ & $-0.52^{+0.16}_{-0.16}$ \\
PSZ2G057.92+27.64 & $ 1.15^{+0.12}_{-0.09}$ & $ 0.56^{+0.03}_{-0.03}$ \\
PSZ2G068.22+15.18 & $-0.26^{+0.05}_{-0.05}$ & $-0.02^{+0.08}_{-0.08}$ \\
PSZ2G075.71+13.51 & $ 1.17^{+0.11}_{-0.10}$ & $ 0.14^{+0.06}_{-0.06}$ \\
PSZ2G080.16+57.65 & $-0.44^{+0.05}_{-0.06}$ & $-0.44^{+0.13}_{-0.12}$ \\
PSZ2G105.55+77.21 & $ 0.03^{+0.04}_{-0.04}$ & $ 0.04^{+0.06}_{-0.06}$ \\
PSZ2G114.79-33.71 & $ 1.17^{+0.12}_{-0.10}$ & $ 0.01^{+0.08}_{-0.07}$ \\
PSZ2G172.74+65.30 & $-0.56^{+0.06}_{-0.07}$ & $ 0.05^{+0.06}_{-0.06}$ \\
PSZ2G243.64+67.74 & $ 0.31^{+0.05}_{-0.04}$ & $ 0.23^{+0.06}_{-0.05}$ \\
PSZ2G287.46+81.12 & $-0.73^{+0.07}_{-0.07}$ & $-0.10^{+0.09}_{-0.08}$ \\
\hline
\end{longtable}
\tablefoot{The quoted uncertainties correspond to the 16th and 84th percentiles.}

\twocolumn
\end{appendix}

\end{document}